\documentclass{article}
\usepackage{a4wide}
\usepackage{amsmath}
\usepackage{amsfonts}
\usepackage{amssymb}
\usepackage{amsthm}
\usepackage{bbm}
\usepackage[utf8]{inputenc}
\usepackage[hidelinks]{hyperref}
\usepackage[capitalise]{cleveref}
\usepackage{appendix}
\usepackage{booktabs}
\usepackage[margin=2.3cm]{geometry}
\usepackage{comment}
\usepackage[numbers]{natbib}
\usepackage{enumitem}

\setlist{nolistsep}
\usepackage{mathtools}
\usepackage{mathrsfs}
\usepackage{lettrine}
\usepackage{mfirstuc}
\usepackage{multicol}
\usepackage{multirow}
\usepackage{makecell}
\usepackage[table]{xcolor}
\usepackage{float}

\usepackage{makecell}
\usepackage{array}

\newtheorem{theorem}{Theorem}[subsection]
\newtheorem{corollary}{Corollary}[subsection]
\newtheorem{lemma}{Lemma}[subsection]

\newcommand{\keywordgroup}[2]{%
  \par\smallskip\noindent\textbf{#1:} #2%
}
\newcommand{\keywords}[1]{\keywordgroup{Keywords}{#1}}
\newcommand{\msc}[2][2020]{\keywordgroup{MSC (#1)}{#2}}

\title{Spherical random field model in log-log scaling and beyond}
\author{Kalle K., Christof K.}
\date{December 2026}

\begin{document}

\maketitle
\begin{abstract}
We investigate the spherical random field model in the presence of volume-scaled d-dimensional random fields,
when the volume scaling asymptotics
are allowed to vary. We investigate the volume-dependence of the quenched model in terms of metastates and overlap distributions. We find the appearance of two critical field strengths, at which 
the behavior of metastates and overlap distribution changes. 
Of particular interest is
a scaling factor of doubly logarithmic form. The model shows self-averaging when large-volume limits are taken in distribution, but a rich non-self-averaging structure shows up when cluster points of states and metastates are investigated in the almost sure sense with respect to the random field distribution. Our results are based on finite-volume approximations of spherical Gibbs measures together with extensions of the Strassen-type functional law of iterated logarithm for paths of random field sums, beyond the classical log-log scaling.  
\msc{82B44, 60G60, 82B20}
\end{abstract}

\tableofcontents

\newpage
\section{Introduction and main results} \label{sec:introductionAndMainResults}

The study of large coupled stochastic systems which show phase transitions at low temperature (i.e. strong coupling) has a long history. Main examples are the Ising model, finite spin models, and models of continuous spins on the real line or with Euclidean local spin space, see 
\cite{Friedli2017, Ge11, Si93}.

When these systems have random interactions like spin glasses 
or random external fields, the phases of the corresponding non-random system may disappear, or in other cases, new phases may actually be created by disorder \cite{Bovier2006}. One challenging aspect is the phenomenon of \textit{random symmetry breaking} (RSB). This means first that, as a function of the volume, a large system may find itself close to one of the available infinite-volume states. Second, the approximating infinite-volume state may however change with the size of the volume. To understand such behavior, and formulate appropriate types of probabilistic limit theorems as the volume gets large, one focuses on different objects: sequences of states, metastates (which are probability measures on states) and overlap distributions (taken between replicas which have the same realization of the disorder parameters).  
The use of overlap distributions comes historically from 
spin glasses, while not being restricted to them. 
Overlaps provide an order parameter 
which is able to indicate collective order in the system also in situations where it is harder to spot than ferromagnetic order. For early powerful heuristic predictions for spin glasses 
see \cite{Mezard1986}, for later rigorous probabilistic works see \cite{Guerra2003, Talagrand2006, Panchenko2013}.  

In \cite{Chatterjee2024} the random field Ising model (RFIM) with size-dependent downscaling of random fields was investigated with a view suggested by spin glass research. More generally the RFIM has been a challenge and a benchmark system for the study of the effect that disorder has on washing out, creation, or modification of 
low temperature phases, see \cite{Aizenman1990, Imry1975, Ding2023, Ding2024, Bricmont1988, Bovier2006, Bissacot2017}. 
We remark that extensions of the methods developed for the study of the RFIM have been successful also in the study of related systems with random-field type disorder. We refer to 
interfacial models, the Widom-Rowlinson model, or related models with continuous degrees of freedom \cite{Dario2024, 
Bovier1994, Cotar2012, Crawford2014, Crawford2024, Jahnel2026}. 

In addition to the short-range RFIM on the lattice, the infinite-range RFIM, also known as the random field Curie-Weiss model (RFCW), has been studied extensively and in greater completeness than the RFIM on the lattice. Chronologically, for the RFCW the appearance of the interesting tricritical points was investigated in \cite{Aharony1978}, subsequently the phase diagram and fluctuations were investigated via large deviations techniques in \cite{AmarodeMatos1991}, followed by an investigation of the random infinite-volume Gibbs states by some of the same authors in \cite{AmarodeMatos1992}. A complete description of the, now considered modern and standard, metastates was given in \cite{Kulske1997}. 
In addition, there has been interest in dynamical problems related to the RFCW, see \cite{Fontes2000, Kulske2007}, and moderate deviations results, see \cite{Lowe2012}. We remark that the model in consideration in this paper is a variation of the vector-valued random field mean-field spherical model whose mathematical study we began in \cite{KoKu2025a}, which is the vector-valued version of the $1$-dimensional model considered in \cite{Koskinen2023}. These two papers concern the investigation of the infinite-volume states and metastates of the corresponding models, which can be explicitly constructed 
for general i.i.d. disorder distributions under some moment conditions. 
These models play the analogous role that the Berlin-Kac model, also known as the spherical model \cite{Berlin1952}, plays to the Ising model, with the additional feature that the interaction is made to be of mean-field type like in \cite{Kastner2006}.

In our recent work \cite{KoKu2025a} we began the derivation of probabilistic limit theorems capturing the volume-asymptotics of the $d$-dimensional spherical model, with quenched mean zero random fields. We investigated two cases: the classical case where random field strengths were volume-independent, and a random field strength with similar asymptotics to \cite{Chatterjee2024}, namely of one over square root of the size of the volume. Central results of our
latter regime were a) replica symmetry breaking for the overlaps and non-self averaging as well as b) non-trivial limit theorems for the metastates, when viewed in a \textit{distributional sense}.  
In the present paper we refine and extend our view on  the same model in two ways: (i)
an emphasis to an \textit{almost sure view} 
to metastates and overlap distributions, 
(ii) analysis for general scaling functions $a_n$, in order to switch from regimes 
of very small disorder to more relevant disorder. 
Our findings display a rich picture of new transitions, which 
underline how different choices of assessing limiting behavior of a large system affect 
visibility of limit sets, and the appearance of critical scales, see \cref{tbl:table1}.

\subsection{The $O(d)$ random field model under different volume-scalings of the random fields} We consider the $d$-dimensional mean-field spherical model in a random external field with volume-dependent scaling. To fix the model, we will, initially, work on the state space of $n \in \mathbb{N}$ copies of $d$-dimensional spins given by $\left( \mathbb{R}^d \right)^n$. On this state space, we define the Hamiltonian $H_n [h] : \left( \mathbb{R}^d \right)^n \to \mathbb{R}$ given by
\begin{align} \label{def:Hamiltonian}
H_n [h] (\phi) := - \frac{1}{2 n} \sum_{i_1,i_2 = 1}^n \left< \phi(i_1), \phi(i_2)\right> - \frac{1}{a_n \sqrt{n}}   \sum_{i=1}^n \left< h(i), \phi(i) \right> ,  
\end{align}
where $h : (\Omega, \mathcal{F}, \mathbb{P}) \to \left( \mathbb{R}^d\right)^\mathbb{N}$ is a random external field with independent identically distributed components which are centered, have finite second moments, and a positive definite covariance matrix $\Sigma$, $(a_n)_{n \in \mathbb{N}}$ is an unbounded positive increasing sequence representing a part of the volume dependent scaling of the random external field, and $\left< \cdot, \cdot \right>$ is the $d$-dimensional Euclidean inner product, and we define the particle number function $N_n : \left( \mathbb{R}^d \right)^n \to \mathbb{R}$ given by
\begin{align}
N_n(\phi) := \sum_{i=1}^n \left< \phi(i), \phi(i) \right> = \sum_{i=1}^n || \phi(i) ||^2 .   
\end{align}
Given the Hamiltonian and the particle number function, we formally define the finite-volume Gibbs states (FVGS) $\mu_n [h]$ as probability measures on $(\mathbb{R}^d)^n$ given by
\begin{align}
\mu_n [h] (d \phi) := \frac{\delta(N_n(\phi) - n)e^{- \beta H_n [h] (\phi)}}{Z_n [h]} d \phi ,    
\end{align}
where $\beta > d$ is an a priori fixed inverse temperature, $\delta (\cdot)$ is the formal Dirac delta function, $d \phi$ is the Lebesgue measure on $( \mathbb{R}^d )^n$, and $Z_n [h]$ are partition functions chosen so that $\mu_n [h]$ are normalized to be probability measures. The probability measures $\mu_n[h]$ are rigorously defined by specifying their action on $f \in C_b ((\mathbb{R}^d)^n)$ given by
\begin{align} \label{def:rigorousDefinitionFVGS}
    \mu_n[h](f) := \left( \int_{\mathbb{S}^{nd - 1}} d \Omega' \ e^{- \beta H_n [h](\sqrt{n} \Omega')} \right)^{-1} \int_{\mathbb{S}^{nd - 1}} d \Omega' \ e^{- \beta H_n [h](\sqrt{n} \Omega')} f (\sqrt{n} \Omega') ,
\end{align}
where $C_b((\mathbb{R}^d)^n)$ is the space of continuous bounded functions on $(\mathbb{R}^d)^n$, and $d \Omega'$ is the volume element corresponding to hyperspherical coordinates on $\mathbb{S}^{nd-1}$.

These measures are initially defined on $(\mathbb{R}^d)^n$, but we will instead extend them to probability measures on $(\mathbb{R}^d)^\mathbb{N}$ by tensoring the Dirac measure at $0$ to the remaining portion of the space. This extension is purely technical, and does not change the practical properties of the finite-volume Gibbs states. From here on out, $\mu_n [h]$ will refer to these extended measures, and they become random probability measures on $(\mathbb{R}^d)^\mathbb{N}$ through the identification $\omega \mapsto h(\omega) \mapsto \mu_n [h (\omega)]$. We will use a convention where objects that depend  explicitly, possibly in a local way, on the random external field $h$, they will be accompanied by the $[h]$ notation. We will omit this notation when the object does not depend on the random external field explicitly, or when the object can be parametrized in a way that the parameter is the sole dependence on the random external field, see \cref{def:mixingMeasure} in \cref{thm:FVGSasymptotic} for an example.

\subsubsection{Complementary views on large-volume behavior: 
finite-volume Gibbs states, metastates and overlap distributions }
In addition to the finite-volume Gibbs states $\mu_n[h]$, we will consider the finite-volume overlap distributions ${R_n^{a,b}} \left( \mu_n[h] \otimes \mu_n[h] \right)$ of two replicas $a$ and $b$ where
\begin{align}
(\phi^a, \phi^b) \in ( \mathbb{R}^d )^\mathbb{N} \times ( \mathbb{R}^d )^\mathbb{N} \mapsto  R_n^{a,b} (\phi^a, \phi^b) := \frac{1}{n} \sum_{i=1}^n \left< \phi^a (i), \phi^b (i)\right> ,   
\end{align}
is the overlap, and ${R_n^{a,b}} \left( \mu_n [h] \otimes \mu_n[h] \right)$ is defined as the push-forward measure of the tensor product of $\mu_n [h]$ with itself by the overlap function $R_n^{a,b}$. We see that the overlap distributions $ R_n^{a,b} (\mu_n [h] \otimes \mu_n[h])$ are random probability measures on $\mathbb{R}$, and they inherit their randomness from the finite-volume Gibbs states $(\mu_n[h])$.

Since both of these collections are probability measures on Polish spaces, we metrize the spaces of probability measures $\mathcal{M}_1 ((\mathbb{R}^d)^\mathbb{N})$ and $\mathcal{M}_1 (\mathbb{R})$ by using the Prokhorov metric, and we recall that convergence in the $1$-bounded $1$-Lipschitz metric, which we will refer to as the bounded Lipschitz metric, is equivalent to convergence in the Prokhorov metric, which is equivalent to weak convergence of probability measures. In notation, we have
\begin{align}
\lim_{n \to \infty} \nu_n = \nu \iff \lim_{n \to \infty} d (\nu_n, \nu) = 0 \iff \forall f \in \operatorname{BL}_1 (X) , \ \lim_{n \to \infty} \nu_n (f) = \nu (f) ,   
\end{align}
where $X$ is a Polish space, $d(\cdot, \cdot)$ is the $1$-bounded $1$-Lipschitz metric on $\mathcal{M}_1 (X)$, $(\nu_n)$ and $\nu$ are probability measures on $X$, and $\operatorname{BL}_1(X)$ is the space of $1$-bounded  $1$-Lipschitz functions on $X$. 

Since we deal with probabilistic objects in this manuscript, we will use distinct terms for convergence of probability measures in the given metric versus convergence of the law (or distribution) of a random variable. For instance, we say that a sequence of random variables $(Y_n)$ in a Polish space $X$ converges in law to another random variable $Y$ in $X$ if the law of $Y_n$ converges to the law of $Y$. This is equivalent to stating that the law of $Y_n$ converges to the law of $Y$ weakly. When we consider convergence of random probability measures, if we say that a sequence of random probability measures $(\mu_n)$ converges (weakly) to another random probability measure $\mu$ almost surely, we mean that the convergence holds almost surely in a given metric. If we say that the same sequence converges in law, then we mean that the law of the random probability measures, which is now a probability measure on a probability measure-valued space. 

Additionally, we will indiscriminately use the notation $d (\cdot, \cdot)$ to refer to different metrics depending on which elements the metric acts on. This usage is consistent in the sense that we will not use two different metrics for the same space.

We implicitly assumed that the space $(\mathbb{R}^d)^\mathbb{N}$ is made into a topological space via the standard countable product topology, and this space can be metrized by a number of metrics. Due to its computational tractability for this particular model, we will use the metric
\begin{align} \label{def:metricProbabilityMeasures}
    d(\phi, \phi') := \frac{1}{C(d)} \sum_{(i,j) \in \mathbb{N} \times [d]} \frac{\min\{|\phi_j (i) - \phi_j' (i)|, 1\}} {2^{i + j}}, \ C(d) := \sum_{(i,j) \in \mathbb{N} \times [d]} \frac{1}{2^{i + j}}
\end{align}
for $\phi, \phi' \in (\mathbb{R}^d)^\mathbb{N}$. Note that the product space $(\mathbb{R}^d)^\mathbb{N}$ appears in two meanings, as the state space of the spins, and the space of the random field. For more details on this particular choice of metric, see \cite[Section 2.2]{KoKu2025a}.

There are now three probabilistic limiting objects we will investigate for the finite-volume Gibbs states $(\mu_n[h])$. The first is the set of cluster points 
\begin{align}
\mathcal{C} \mathcal{P} (\mu_n[h]) := \left\{ \mu[h] \in \mathcal{M}_1 ((\mathbb{R}^d)^\mathbb{N}) : \exists (n_k), \ \lim_{k \to \infty} \mu_{n_k} [h] = \mu[h] \right\} \ \text{a.s.,} 
\end{align}
where a.s. stands for almost surely with respect to the underlying probability space of the random external field $h$. When the set of cluster points points has a non-singleton structure, we say that the model exhibits chaotic size dependence (CSD), see \cite{Newman1996}. 

For the second, consider the convergence in law of the pair $(h,\mu_n[h])$. While such an object may have multiple distributional limit points for a general model, we will see 
that there is a unique distributional limit in our 
model, which we denote 
by $\mathcal{K}(dh,d\mu)$. From here 
the AW-metastate $\kappa[h](d\mu)$ 
appears as the $\mathbb{P}$-a.s. unique probability kernel from random field configurations to infinite-volume Gibbs states obtained via the disintegration 
formula $\mathcal{K}(d\mu, dh)=\int \mathbb{P}(dh)\kappa[h](d\mu)$.

For the third, we introduce the sequence of empirical distributions $(\overline{\kappa}_N[h])$ given by
\begin{align}
\overline{\kappa}_N [h]:= \frac{1}{N} \sum_{n=1}^N \delta_{\mu_n[h]} .    
\end{align}
The empirical distributions are known as Newman-Stein metastates (NS metastates) due to Newman and Stein \cite{Newman1997}. For the empirical distributions, we are interested in both the cluster points
\begin{align}
\mathcal{C} \mathcal{P} (\overline{\kappa}_N [h]) := \left\{ \overline{\kappa}[h] \in \mathcal{M}_1(\mathcal{M}_1 ((\mathbb{R}^d)^\mathbb{N})) : \exists (N_k), \ \lim_{k \to \infty} \overline{\kappa}_{N_k} [h] = \overline{\kappa}[h] \right\} \ \text{a.s.,}    
\end{align}
and the convergence in law of $(\overline{\kappa}_N[h])$.

For the overlap distributions $( R_n^{a,b} (\mu_n [h] \otimes \mu_n [h]))$, we are interested in two probabilistic limiting objects. The first is the set of cluster points
\begin{align}
\mathcal{C} \mathcal{P} ({R_n^{a,b}} \left( \mu_n [h] \otimes \mu_n [h] \right)) := \left\{ \eta^{a,b} [h] \in \mathcal{M}_1 (\mathbb{R}) : \exists (n_k), \ \lim_{k \to \infty} {R_{n_k}^{a,b}} \left( \mu_{n_k} [h] \otimes \mu_{n_k} [h] \right) = \eta^{a,b} [h] \right\}  \text{ a.s.,}  
\end{align}
and the second is the set of limiting points which are attainable using the convergence in law of ${R_n^{a,b}} \left( \mu_n [h] \otimes \mu_n [h] \right)$.

\subsubsection{Spin glass features}

In \cite{Chatterjee2024}, there are three features used to characterize spin glass behavior: replica symmetry breaking (RSB), non-self averaging (NSA), and ultrametricity. Without going into details concerning RSB and ultrametricity, we remark that these two properties for the present model can be dealt with in the same way as in \cite{KoKu2025a}, and they do not display any new features. Instead, we focus now on more interesting properties of the overlap distribution itself.

If the overlap distribution satisfies
\begin{align*}
    \lim_{n \to \infty} d \left( R_n^{a,b} (\mu_n [h] \otimes \mu_n[h]), \mathbb{E} R_n^{a,b} (\mu_n [h] \otimes \mu_n[h])\right) = 0 \text{ a.s.,}
\end{align*}
we say that it is self-averaging in the almost sure sense.

If the law $\mathcal{L}$ of the overlap distribution under $\mathbb{P}$ satisfies
\begin{align*}
    \lim_{n \to \infty} d \left( 
    \mathcal{L}(
        R_n^{a,b} (\mu_n [h] \otimes \mu_n[h])), \delta_{\mathbb{E} R_n^{a,b} (\mu_n [h] \otimes \mu_n[h])}\right) = 0
\end{align*}
we say that it is self-averaging 
in law. 
Otherwise, we say that it is non-self averaging, that is NSA holds. 

There are non-trivial transitions under variation of the downscaling of the random fields for NSA, as we will see. 
\\

\subsubsection{Appearance of two critical field strengths}
A motivation of our work is 
\cite[Theorem 2.8]{Chatterjee2024}
concerning the RFIM with volume-scaled fields.  
It is referred to as a theorem about 
 "Failure of spin glass behavior at other field strengths". 
It says that non-self averaging (NSA) for the overlap distribution 
takes only place when  the downscaling of the random field strength is asymptotically given by $\sqrt{n}$. NSA means in this context that the overlap distribution has a non-deterministic large-volume limit.

Let us be a bit more specific. 
The overlap distribution is a \textit{random} probability distribution 
(on the space  of possible scalar products of unbounded spins which is the real line). It is random w.r.t. the underlying quenched disorder,  and so 
one may adopt different views to qualify its large-volume behavior. 
\cite[Theorem 2.8]{Chatterjee2024} for the RFIM is valid 
when one looks at the large volume limit in a distributional sense (or in the sense of convergence in probability)
w.r.t the quenched randomness. The corresponding result carries over to our model, too, as we will see. 

On the other hand, another interesting probabilistic way of looking to overlaps, 
in large volumes is to characterize the behavior in an \textit{a.s. sense 
w.r.t. quenched randomness}. Here things become 
richer, and we see an explicit characterization 
for the a.s. limit points 
of the overlap distribution appearing in the log-log scaling, in which a non-singleton compact set of limiting overlap distributions appears. This set is  explicitly given 
by the Lebesgue-continuous measures  
 $\rho^{R}$ which have forgotten any local dependence 
of random fields, and where $R\in [0,\Vert \Sigma \Vert_2^{\frac{1}{2}}]$ and 
$\Vert \Sigma \Vert_2$ is the maximal eigenvalue of the covariance matrix. For a precise definition, see \cref{eq:overlapAsymptotic}.

\subsection{Results: Unfoldings of limit points of metastates and overlaps under increasing field strength}

We will describe in our paper how the infinite-volume behavior of our disordered system changes as the \textit{random-field strength} is varied. The random field strength 
is for us a volume-dependent scaling function. It appears as a parameter 
(besides inverse temperature and the field distribution). 
Thinking in terms of singularity unfoldings: starting from a degenerate simple case, increasing the parameter produces progressively richer structures. Correspondingly the parameter space splits into regions of structural stability and a bifurcation set where qualitative changes occur. We consider in this work the following scaling regimes, and describe how states, metastates (in different topologies) and overlaps unfold across them: \medskip
\begin{enumerate}
    \item Super-loglog downscaling $\lim_{n\to \infty } \frac{a_n}{\sqrt{2 \log\log n}}=\infty$.
    \item First critical case: loglog downscaling $\lim_{n\to \infty } \frac{a_n}{\sqrt{2 \log\log n}}=1$.
    \item Subloglog downscaling $\lim_{n\to \infty} \frac{a_n}{\sqrt{2 \log\log n}}=0$.
    \item Second critical case: downscaling $\lim_{n \to \infty} a_n=1$.
\end{enumerate}\medskip
The last regime was partly treated in our earlier paper \cite{KoKu2025a}; here we give a more refined analysis of almost-sure limit points of the AW metastate, based on new results for squareroot-downscaled paths \cref{thm:empiricalClusterPoints}. In fact, we supply the missing resolution of the limit points of the NS metastates in the constant downscaling case in \cref{thm:NSLimitPointsConstantDownscaling}. The main conclusions are summarized in the table below.

\subsubsection*{Sets of Gibbs measures}
The model shows continuous symmetry breaking at low temperature $\beta>d$, for $d\geq 2$. 
We will frequently encounter the following probability measures and following special subsets of Gibbs measures.  We write
\begin{equation}
\begin{split}
&\mathcal{G}= \left\{
\int_{\mathbb{S}^{d-1}}\alpha(d\Omega) \ \nu_\Omega :
\alpha \in\mathcal{M}_1(\mathbb{S}^{d-1}) \right\}\cr
&
\text{with the Gibbs product measures } \nu_{\Omega}=\mathcal{N}\left(\sqrt{1 - \frac{d}{\beta}}\Omega, \frac{1}{\beta}I_d \right)^{\bigotimes \mathbb{N}}\text{over $d$-dimensional Gaussians} \cr
&\text{ex }\mathcal{G}=\{\nu_{\Omega} : \Omega \in \mathbb{S}^{d-1}\}\cr
&\mathcal{G}^\text{tilt} (A)
=\{\bar\nu_{z} :  z\in A \}
= \left\{\int\tau_z(d\Omega) \ \nu_\Omega : z\in A 
\right\}\text{ for }  A \subset \mathbb{R}^d \cr
&\text{with the tilting measures } 
\tau_z(d\Omega)  := \left( \int_{\mathbb{S}^{d-1}} d \tilde\Omega \ e^{\sqrt{\beta(\beta -d)} \left< \tilde\Omega, z\right>} \right)^{-1} \ e^{\sqrt{\beta(\beta -d)} \left< \Omega, z \right>} d\Omega  ,
\end{split}
\end{equation}
where $\mathcal{G}$
is the set of  all Gibbs measures, the set of extremals $\operatorname{ex} \mathcal{G}$  consists of the pure states $\nu_\Omega$ (with magnetization pointing in direction $\Omega$), and the set of tilted Gibbs measures $\mathcal{G}^{\operatorname{tilt}} (A)$ consists of the measures $\overline{\nu}_z$ 
(being defined as special non-trivial 
convex combinations with the kernels $\tau_z$. 
We note that the closure of all the tilted measures is the disjoint union $\overline{\mathcal{G}^\text{tilt}(\mathbb{R}^d)}
=\mathcal{G}^\text{tilt}(\mathbb{R}^d)\cup 
\text{ex }\mathcal{G}$.

While the effect of the random fields does not enter the above sets, and there is no local dependence remaining (due to downscaling), the random fields cause 
intricate behavior in the \textit{approach} to these sets. This is the content of our work, of which we will give a non-technical overview now, before providing full theorems in \cref{sec:mainResults}. 
\rowcolors{2}{gray!25}{white}
\begin{table}[H] 
\centering

\begin{tabular}{c!{\vrule width 0.6pt}c|c|c|c}
\rowcolor{gray!50}

\multicolumn{1}{c|}{$(a_n)$} 
& {super-loglog} 
& {loglog} 
& {sub-loglog} 
& {constant}\\

\Xhline{0.6pt} 

\rule{0pt}{5mm}
FVGS a.s. 
& \multicolumn{1}{c|}{$ \{\overline{\nu}_0 \}$} 
& $\mathcal{G}^{\operatorname{tilt}} (\Sigma^{\frac{1}{2}} \overline{B_d(0,1)})$ 
& \multicolumn{2}{c}{$\overline{\mathcal{G}^{\operatorname{tilt}} (\mathbb{R}^d)}$} \\

\rule{0pt}{5mm}
NS-metastate a.s. 
& \multicolumn{1}{c|}{$\{\delta_{ \overline{\nu}_0} \}$} 
& $ \left\{\int_0^1 dt \ \delta_{\overline{\nu}_{\frac{f(t)}{\sqrt{t}}}} :  ||  \Sigma^{-\frac{1}{2}} \dot{f}||_{L^2 (0,1)} \leq 1 \right\}$ 
& \multicolumn{2}{c}{$\mathcal{M}_1 (\overline{\mathcal{G}^{\operatorname{tilt}} (\mathbb{R}^d)})$} \\

\rule{0pt}{5mm}
overlap distribution a.s. 
& \multicolumn{1}{c|}{$\{ \rho^0\}$} 
& $\{ \rho^R : R \in [0, || \Sigma ||^{\frac{1}{2}}_{2}\}$ 
& \multicolumn{2}{c}{$\overline{\{ \rho^R : R \in [0, \infty)\}}$} \\ 

\Xhline{0.6pt}

\rule{0pt}{4mm}
AW-metastate
& \multicolumn{3}{c|}{$\delta_{\overline{\nu}_0}$} 
& $\mathbb{E}_{B} \delta_{\overline{\nu}_{ B(1)}}$ \\

\rule{0pt}{4mm}
NS-metastate in law
& \multicolumn{3}{c|}{$\delta_{\overline{\nu}_0}$} 
& $\int_0^1 dt \ \delta_{\overline{\nu}_{t^{- \frac{1}{2}} B(t)}}$ \\

\rule{0pt}{4mm}
overlap distribution in law
& \multicolumn{3}{c|}{$\rho^0$} 
& $\rho^{|| B_1||}$ \\

\Xhline{0.6pt}

\rule{0pt}{4mm}
NSA in law/NSA a.s.
& \multicolumn{1}{c|}{no/no} 
& \multicolumn{2}{c|}{no/yes}  
& yes/yes \\

\end{tabular}

\caption{Our results on a.s. cluster points vs. limits in law. The block of the first 3 lines describes the a.s. cluster points (w.r.t. disorder distribution) of finite-volume Gibbs states, Newman-Stein metastate, and overlap distribution, as they unfold going through the four regimes of volume-scalings from left to right.  The next block of 3 lines describes how Aizenman-Wehr metastate, NS metastate and overlap distribution unfold from left to right, when they are viewed in law (w.r.t. disorder distribution). The last line refers to the appearance of non-self averaging for the overlap when going from left to right. 
}
\label{tbl:table1}
\end{table}

Note that the function space of the cluster points of the NS-metastate appearing in the table also contains the requirements 
$f(0)=0$, and that $f$ is absolutely continuous, and 
we have used the notation 
$||g||_{L^2 (0,1)}= \left( \int_0^1 dt \ ||g(t)||^2 \right)^{\frac{1}{2}} $.
To understand the second block of the table note that  $B(t)$ is a $d$-dimensional mean-zero Brownian motion, 
such that $B_1$ has the same covariance matrix $\Sigma$ as a single-site random field variable $h(i)$. The limiting overlap 
distribution $\rho^R$ is given by
\begin{align} \label{eq:overlapAsymptotic}
    \rho^R := \int_{\mathbb{S}^{d-1}} \tau_{R e_1} (d \Omega^a) \int_{\mathbb{S}^{d-1}} \tau_{R e_1} (d \Omega^b) \ \delta_{\left( 1 - \frac{d}{\beta} \right) \left< \Omega^a, \Omega^b\right>} \text{ for } R > 0 \text{ and } e_1 \in \mathbb{S}^{d-1} \text{ arbitrary}. 
\end{align}

Note as a consistency check  that decreasing the size 
of randomness by sending the 
covariance matrix $\Sigma$ to zero, acts 
in the direction of recovering 
the results without randomness, 
as for instance the cluster points of the FVGSs in loglog 
scaling then reduce to the singleton $\overline{\nu}_0$.

Let us now comment in more detail on our 4 regimes going from left to right in the table, and see how the unfolding occurs on the different levels of the infinite-volume description.

\subsubsection*{1. Super-loglog downscaling (subcritical strength of randomness)} 

In the case of faster-than loglog downscaling of the random fields, the large-volume behavior of the system is fully 
dominated by the non-extremal Gibbs state 
$ \overline{\nu}_0$ which is the symmetric sphere average 
over the pure states of the non-random model. 
In this scaling 
the fluctuations of the random fields are too weak 
to put a bias in the direction $\Omega$ of one of the pure states $\nu_{\Omega}$. 
This implies that there is a single deterministic limit of the FVGS, even for almost every 
realization of random fields.

The corresponding behavior is reflected for the metastates, resulting in the Dirac measure on the very same symmetric sphere average 
$\delta_{ \overline{\nu}_0 }$. This is 
true both for AW- and NS-metastate, and even when 
we look at the limit points of the NS-metastate in the a.s. sense 
w.r.t. the choice of the random field realizations. 

The overlap distribution converges to the deterministic 
distribution $\rho^0$ which has forgotten 
any dependence on the random fields. 
We recall that, when a deterministic limiting distribution occurs one says 
that the system shows self-averaging. 
This distribution is 
the same that two systems without any random 
fields would have. 
The latter convergence of the overlap distribution 
takes place even for almost every realization of 
the random fields (not only in a distributional sense). For this a.s. behavior 
to be true the super loglog scaling is really essential, as we will see, when we come to the next regime. 

Note that while there are uncountably many 
pure states, they can not be found by looking at subsequential limit points of volume sequences on any level. 
The whole picture is that of a system in 
zero random fields. Note that the constructions of both metastates, the AW-metastate 
and the NS-metastate, work perfectly well even 
for deterministic fields. So the extreme case 
of $a_n=\infty$ leading to zero fields 
is included in this regime.

 \subsubsection*{2. Loglog downscaling (critical strength of randomness for a.s. view)}
In the case of loglog downscaling of the random fields, novelties occur when FVGS, metastates, and overlap distributions are viewed in the a.s. 
sense w.r.t. the random field distributions. We view this downscaling as particularly interesting, 
as it is the fastest downscaling in which 
the randomness of the fields starts to become visible, w.r.t. almost sure 
(w.r.t. randomness) properties.

Now the large-volume behavior of the system 
turns out to be governed by a set of non-extremal Gibbs states $\overline{\nu}_z$, where 
$z$ is running in a covariance-dependent \textit{compact set}. Note that this set does not contain the pure states, 
as all $\overline{\nu}_z$ are nontrivial mixtures of the pure states
with mixing measure $\tau_z(d\Omega)$ which   is absolutely continuous with strictly positive density w.r.t. the Lebesgue measure on the sphere.

We thus obtain more limit points than in the super loglog downscaling, where we obtained just one element, namely 
the symmetric sphere average 
of the pure states of the non-random model. 
In this scaling 
the fluctuations of the random fields are still not strong enough to favor one direction of the sphere in such a way that a pure state would be seen as an a.s. subsequential limit. 
Coming to the metastates, we see 
that a distributional limit shows 
no surprises and both AW and NS metastates have a determistic limit given by $\delta_{ \overline{\nu}_0 }$, which is the Dirac measure on the symmetric sphere average of pure states of the non-random model. 
The phenomenon of seeing a set of non-symmetric non-pure states, 
is reflected again for the NS metastate when looked at 
in the a.s. sense w.r.t. RF distribution. 
Here the cluster points are mixtures 
over non-pure states. 

It is worthwhile to note that 
these a.s. cluster points of the NS metastate do not contain the distributional limit of the metastates 
$\delta_{\bar\nu_{z}}$, unless $z=0$. 
Last, the overlap distribution converges to the deterministic 
distribution $\rho^0$ which has forgotten 
any dependence on the random fields, but it does so only when we look at it in a distributional sense.  
Taken in the a.s. sense however we see 
a non-singleton compact set of overlap distributions emerging, which 
only sees the strength of the random fields, 
appearing as the maximal eigenvalue of the covariance matrix. 
As this limit is 
non-deterministic we have NSA in 
the a.s. sense.

\subsubsection*{3. Sub-loglog downscaling}

In this regime we still see a Dirac measure 
on the level of metastates in the distributional sense. Viewed in the a.s. sense, we see an unfolding of the set of cluster points on all three levels of FVGS, NS-metastes, and overlap distributions.

Informally 
speaking, the cluster points of the system show 
the maximal possible disorder which is expressible in terms of  the $z$-tilted measures $\bar \nu_z$.
For the explanation let us compare with the a.s. cluster points of NS-metastate in the loglog downscaling. 
Making randomness asymptotically more relevant we will prove that in the condition $\int_0^1 \Vert \Sigma^{-\frac{1}{2}}\dot f(t)\Vert^2_2 dt \leq 1$,  
on the possible limit points of paths $f$, 
the requirement smaller than $<1$
has to be replaced by $<\infty$. 
A second step of the proof is to show that in this way all Borel measures can be realized, and 
$\mathcal{M}_1(\overline{\mathcal{G}^\text{tilt}})
         =\overline{\{\int_{[0,1]} \delta_{\bar\nu_{f_t/\sqrt{t}}} dt, \,\, \int_0^1 \Vert \dot f(t)\Vert^2 dt<\infty \}}$.

\subsubsection*{4. Second critical downscaling}
This downscaling was considered 
in \cite{Chatterjee2024} for the random field Ising model, and in our earlier paper \cite{KoKu2025a}. 
We see now that it is the weakest downscaling which leads to a 
non-trivial AW-metastate for our model. It also has a non-trivial law of the NS-metastate. 

In the a.s. view w.r.t disorder, we see the same behavior as in the previous intermediate regime. While that was already shown 
in our first paper \cite{KoKu2025a} for the FVGS,  
it is a new result of the present paper, that also the cluster points of the NS metastate are all mixtures derived from the $z$-tilted measures.

\subsubsection*{Barycenters 
(metastate average states) of NS metastate, in sub-loglog and second critical downscaling}

The barycenter (sometimes spelt baricenter) of a metastate $\kappa(d\mu)$ is by definition its expected value $\int \kappa(d\mu)\mu$ where the integral runs over the
infinite-volume Gibbs states of the model. It is also referred to as \textit{metastate 
average state} in the literature (see 
\cite[Section II]{Read2024}). 
In this way the barycenter is itself an infinite-volume Gibbs state. In general it is random w.r.t disorder.  
For more details see  \cite{Aizenman1990, Stein2013, Cotar2018, Read2024}. 

What can we say about the barycenters of the a.s. limit points of the NS-metastate, as a subset of 
all Gibbs measures, in the last two regimes? 
Recall for our model that in the last two regimes we found that 
the a.s. cluster points of the NS-metastate are given by the set $\mathcal{M}_1(\overline{\mathcal{G}^\text{tilt}})$. While this is a very rich set, it is not the biggest possible set, as it does 
not contain all measures on Gibbs measures, 
but only those compatible with the appearance 
of the tilted measures. 

Let us note that the corresponding set of barycenters satisfies
$\overline{\{\int\eta(dz) \ \bar\nu_{z} :  \eta\in \mathcal{M}_1(\mathbb{R}^d)\}}
=\mathcal{G}$.      
This will be proved below in \cref{thm:barycenters}, using that our tilted measures can approximate pure states with arbitrary precision. 
Hence we arrive at the statement that the barycenters of the a.s. limit points of the NS-metastate are in fact \textit{all Gibbs measures}. 
Summarizing, the barycenter, being a reduced object derived from a metastate,  does not contain enough information 
about the NS-metastate, to be able to show the non-trivial mixture structure which is seen in the cluster points of the NS-metastate itself.  
In short, this underlines in our model that metastates are much richer objects than their barycenters.


\section{Preparatory lemmas} \label{sec:lemmasAndMainTheorems}
\rowcolors{2}{gray!25}{white}
\begin{table}[H] 
\centering

\begin{tabular}{c!{\vrule width 0.6pt}c|c|c}
\rowcolor{gray!50}

\multicolumn{1}{c|}{Object} 
& {Polish space}  
& {Mode of convergence} \\

\Xhline{0.6pt} 

\rule{0pt}{5mm}
$\phi$ &
$(\mathbb{R}^d)^\mathbb{N}$  &
$ \frac{1}{C(d)} \sum_{(i,j) \in \mathbb{N} \times [d]} \frac{\min\{|\phi_j (i) - \phi_j' (i)|, 1\}} {2^{i + j}}$

\\

\rule{0pt}{5mm}
$\mu_n [h]$ &
$\mathcal{M}_1 ((\mathbb{R}^d)^\mathbb{N})$  &
$ \mu_n [h ](f) \text{ a.s.}, \ f \in \operatorname{BL}_1 ((\mathbb{R}^d)^\mathbb{N})$

\\

\rule{0pt}{5mm}
Law of $\mu_n[h]$ &
$\mathcal{M}_1(\mathcal{M}_1 ((\mathbb{R}^d)^\mathbb{N}))$ &  
$ \mu_n [h ](f) \text{ in law}, \ f \in \operatorname{BL}_1 ((\mathbb{R}^d)^\mathbb{N})$

\\

\rule{0pt}{5mm}
$\overline{\kappa}_N [h]$ &
$\mathcal{M}_1(\mathcal{M}_1 ((\mathbb{R}^d)^\mathbb{N}))$ & 
$ \overline{\kappa}_N [h ](f) \text{ a.s.}, \ f \in \operatorname{BL}_1 (\mathcal{M}_1((\mathbb{R}^d)^\mathbb{N}))$

\\

\rule{0pt}{5mm}
Law of $\overline{\kappa}_N [h]$ &
$\mathcal{M}_1 (\mathcal{M}_1(\mathcal{M}_1 ((\mathbb{R}^d)^\mathbb{N})))$ & 
$ \overline{\kappa}_N [h ](f) \text{ in law}, \ f \in \operatorname{BL}_1 (\mathcal{M}_1((\mathbb{R}^d)^\mathbb{N}))$

\\

\rule{0pt}{5mm}
${R_n^{a,b}} \left( \mu_n [h] \otimes \mu_n[h] \right)$ &
$\mathcal{M}_1 (\mathbb{R})$ & 
$ {R_n^{a,b}} \left( \mu_n [h] \otimes \mu_n[h] \right) (f) \text{ a.s.}, \ f \in \operatorname{BL}_1 (\mathbb{R})$

\\

\rule{0pt}{5mm}
Law of ${R_n^{a,b}} \left( \mu_n [h] \otimes \mu_n[h] \right)$ &
$\mathcal{M}_1(\mathcal{M}_1 (\mathbb{R}))$ &  
$ {R_n^{a,b}} \left( \mu_n [h] \otimes \mu_n[h] \right)(f) \text{ in law}, \ f \in \operatorname{BL}_1 (\mathbb{R})$

\end{tabular}

\caption{\label{tbl:table2} A summary of the various probabilistic objects and their associated canonical modes of convergence. The spaces $\mathbb{R}^d$ for any $d \in \mathbb{N}$, including $d = 1$, are equipped with the standard Euclidean metric. The countable product space $(\mathbb{R}^d)^\mathbb{N}$ is equipped with the particular metric given in the table. Any space of probability measures on a Polish space $X$ is metrized using the bounded Lipschitz metric, where the boundedness and Lipschitz property are w.r.t. the underlying Polish space. }
\end{table}
In this section, we will present the necessary frameworks and intermediate lemmas to prove the main theorems, which will be given in their full form in \cref{sec:mainResults}, and are summarized in the \cref{tbl:table1}.

For the convenience of the reader, we present \cref{tbl:table2} as a reference for the various probabilistic objects and their modes of convergence that one will encounter. 

\subsection{Finite-volume states and metastates}
The key observation is that the finite-volume Gibbs states can be written in the following \textit{mixture representation}
\begin{align} \label{eq:mixtureRepresentation}
\mu_n[h] =  \int_{B_{2d}(0,1)}  \alpha_n [h] (dxdy) \ \nu_n^{x,y} [h] ,    
\end{align}
where $B_{2d}(0,1)$ is the unit ball in $\mathbb{R}^{2d}$, $dxdy$ is the Lebesgue measure on $B_{2d}(0,1)$, $\alpha_n$ is a probability measure on $B_{2d}(0,1)$ referred to as the \textit{mixture probability measure} that is absolutely continuous with respect to the Lebesgue measure with density given by
\begin{align} \label{def:mixingProbabilityMeasure}
\alpha_n [h](dxdy) := \frac{1}{Z_n} \frac{e^{n \psi_n [h](x,y)}}{(1 - ||x ||^2 - || y ||^2)^{d+1}} dx dy,    
\end{align}
$\psi_n [h] : B_{2d} (0,1) \to \mathbb{R}$ is the \textit{finite-volume exponential tilting function} given by
\begin{align}
\psi_n [h](x,y) := \frac{\beta}{2} || x ||^2 + \beta \left< \frac{m_n[h]}{a_n \sqrt{n}}, x \right> + \beta \left< \frac{s_n[h]}{a_n \sqrt{n}}, y \right> + \frac{d}{2} \ln (1 - ||x ||^2 - || y ||^2) ,    
\end{align}
where $|| \cdot ||$ is the Euclidean norm on $\mathbb{R}^d$, and we have introduced the \textit{sample mean} $m_n[h]$ and the \textit{sample standard deviation} $s_n[h]$ given by
\begin{align}
m_n[h] := \frac{1}{n} \sum_{i=1}^n h (i) \text{ and } , \ (s_n [h])_j = \sqrt{\frac{1}{n} \sum_{i=1}^n h_j(i)^2 - (m_n[h])_j^2} \text{, where } \forall j \in \{1,2,...,d\},     
\end{align}
and the $\nu_n^{x,y} [h]$ are probability measures on $(\mathbb{R}^d)^\mathbb{N}$ that we refer to as \textit{shifted microcanonical probability measures}. The explicit form of the shifted microcanonical probability measures can be obtained by a particular conditioning procedure on Gaussian measures, but the exact details are not relevant to this manuscript. For these measures, we will only need the exact asymptotics given in \cref{thm:SMPMlimit}, which was already given a proof in \cite{KoKu2025a}. For the missing details on how to rigorously derive this mixture representation, see \cite[Section 2.1]{KoKu2025a} and the associated \cite[Appendix A]{KoKu2025a}.

By the law of large numbers, it follows that
\begin{align}
\lim_{n \to \infty} m_n[h] = 0 \text{ a.s. and}\lim_{n \to \infty} (s_n[h])_j = \sqrt{\mathbb{E} h_j (i)^2} \text{ a.s.,}    
\end{align}
from which we obtain
\begin{align}
\lim_{n \to \infty} \sup_{(x,y) \in B_{2d} (0,1)} |\psi_n [h](x,y) - \psi(x,y)| = 0 \text{ a.s.,}    
\end{align}
where we have defined the \textit{limiting exponential tilting function} $\psi : B_{2d}(0,1) \to \mathbb{R}$ given by
\begin{align} \label{def:limitingETF}
\psi(x,y) := \frac{\beta}{2} || x ||^2 + \frac{d}{2} \ln (1 - || x ||^2 - || y ||^2) .    
\end{align}
Since the limiting exponential tilting function does not depend on the angular variables of $x$, we will often also write $\psi(r,y) := \psi(r \Omega, y)$ for $r > 0$. Since we have apriori fixed the inverse temperature $\beta > d$, the set of \textit{global maximizing points} $M^*$ of $\psi$ is given by
\begin{align} \label{def:globalMaximizingPoints}
    M^* := \sqrt{1 - \frac{d}{ \beta}} \mathbb{S}^{d - 1} \times \{ 0 \} ,
\end{align}
which can be deduced by direct calculation.
\subsection{Asymptotics of finite-volume states}
In this subsection, we summarize known results and develop some new results concerning asymptotics of the various finite-volume objects appearing in the manuscript. 
\subsubsection{Gibbs states}
Consider now the mixture representation given in \cref{eq:mixtureRepresentation}, we separately analyze the asymptotics of the shifted microcanonical probability measures $\nu_n^{x,y} [h]$ understood now as random probability measure-valued maps with domains given by $B_{2d}(0,1)$, and the asymptotics of the mixture probability measures $\alpha_n [h]$ as random probability measures on $B_{2d}(0,1)$. To understand which types of results we would like to obtain, suppose that there exists some target limiting objects $\alpha[h] \in \mathcal{M}_1 (B_{2d}(0,1))$ and $\nu^{x,y} [h] \in \mathcal{M}_1 ((\mathbb{R}^d)^{\mathbb{N}})$, where the mapping $(x,y) \mapsto \nu^{x,y} [h]$ is continuous.
We have the following inequality
\begin{align} \label{eq:mixtureRepresentationTriangleInequality}
    d (\alpha_n [h] (\nu_n^{\cdot, \cdot} [h]), \alpha [h] (\nu^{\cdot, \cdot} [h])) \leq \sup_{(x,y) \in B_{2d}(0,1)} d (\nu_n^{x,y} [h], \nu^{x,y} [h]) + d (\alpha_n[h] (\nu^{\cdot, \cdot} [h]), \alpha [h] (\nu^{\cdot, \cdot} [h])) ,
\end{align}
which implies that if we have uniform parametric control of the shifted microcanonical probability measures, sufficient compact regularity of the limit of the limiting microcanonical probability measures, and weak convergence of the mixture probability measures, we have control of limit of the FVGS.

To this end, the first result concerns the uniform parametric convergence of the shifted microcanonical probability measures in the large-volume limit, which can be understood as the rigorous justification of swapping the delta functions present in the shifted microcanonical probability measures, which are related to the conditioning procedure described previously, with their corresponding exponentially tilted counterparts. 
\begin{lemma} \label{thm:SMPMlimit} We have
\begin{align*}
\lim_{n \to \infty} \sup_{(x,y) \in B_{2d}(0,1)} d (\nu_n^{x,y} [h], \nu^{x,y} [h]) = 0 \text{ a.s.,}    
\end{align*}
where $\nu^{x,y} [h]$ is a product probability measure on $(\mathbb{R}^d)^\mathbb{N}$ with single site single component marginal distributions $\nu^{x,y} [h] |_{(i,j)}$ given by
\begin{align} \label{eq:distributionSMCMLimit}
\nu^{x,y} [h]|_{(i,j)} \sim \sqrt{\frac{1 - || x ||^2 - || y ||^2}{d}} G_j(i) + x_j + y_j \frac{h_j(i)}{\sqrt{\mathbb{E} h_j(i)^2}} ,   
\end{align}
where $\sim$ means that the left-hand side is distributed according to the random variable on the right-hand side, and $G$ is a standard Gaussian on $(\mathbb{R}^d)^\mathbb{N}$ which lives on a different probability space than the random external field $h$. Note that in this notation the $\sim$ means with respect to the Gaussian randomness $G$, and the randomness of the external random field $h$ is separate.
\end{lemma}
\begin{proof} For the proof, see \cite[Lemma 3.1]{KoKu2025a}, and recall that the metric on $(\mathbb{R}^d)^\mathbb{N}$ is given by \cref{def:metricProbabilityMeasures}, while the metric $d(\cdot, \cdot)$ appearing in the lemma is the bounded Lipschitz metric.
\end{proof}
\noindent
The second results concerns the sharp asymptotics of the mixture probability measure. The idea is that the limiting exponential tilting function $\psi$ has an $O(d)$-symmetric collection of global maximizers $M^*$, at least when considering the $x$-variable. A weak large deviations principle, using the provided uniform convergence via the strong law of large numbers, already shows that the asymptotic limits of the mixture probability measure $\alpha_n [h]$ should \textit{concentrate} on $M^*$. The following result goes further and fully specifies the sharp asymptotics using a \textit{parametrically uniform Laplace method.} 
\begin{lemma} \label{thm:MPMasymptotic}
We have
\begin{align*}
\lim_{n \to \infty} d (\alpha_n [h], \alpha_{\frac{S_n[h]}{a_n \sqrt{n}}}) = 0 \text{ a.s.,}
\end{align*}
where $\alpha_z$ is a probability on $B_{2d}(0,1)$ given by 
\begin{align}
\alpha_z  := \left( \int_{\mathbb{S}^{d-1}} d \Omega \ e^{\sqrt{\beta(\beta -d)} \left< \Omega, z\right>} \right)^{-1} \int_{\mathbb{S}^{d-1}} d \Omega \ e^{\sqrt{\beta(\beta -d)} \left< \Omega, z \right>} \delta_{\sqrt{1 - \frac{d}{\beta}} \Omega, 0}     , 
\end{align}
where $d \Omega$ is the angular part of the measure for standard hyperspherical coordinates on $\mathbb{S}^{d-1}$, and $S_n[h] := \sum_{i=1}^n h(i)$.
\end{lemma}
\begin{proof}[Proof of \cref{thm:MPMasymptotic}] The statement of this lemma is slightly different to the similar one of \cite[Lemma 5.4]{KoKu2025a}, but we will adapt a more compact streamlined version of the referenced lemma. This proof proceeds in four steps. In the first step, we will condition the probability measures $\alpha_n$ to good sets, in the second step we will prove pointwise asymptotics of the probability measures $\alpha_n$ by using the Laplace method, in the third step we will elevate the pointwise asymptotics to uniform asymptotics, and in the final step we will complete the proof of the lemma using the previous steps. For the convenience of the reader, we again remark that the metric $d (\cdot, \cdot)$ appearing in the result is the bounded Lipschitz metric on probability measures on $B_{2d}(0,1)$.

\textit{Step 1}: Since $\psi_n$ converges uniformly to $\psi$ on $B_{2d}(0,1)$, we can prove concentration to the set $M^*$ at an exponential rate using the same method as in \cite[Theorem 2.2.2 and Lemma 2.2.4]{Koskinen2023} or \cite[Lemma 3.4]{KoKu2025a}, and it follows that
\begin{align} \label{thm:weakLDP}
\lim_{n \to \infty} \alpha_n(A) = 0  \text{ a.s.,} 
\end{align}
for any relatively open $A \subset B_{2d}(0,1)$ such that $A \cap M^* = \emptyset$. Since the pair of variables $(||x ||, y)$ concentrates to $\left(\sqrt{1 - \frac{d}{\beta}},0 \right)$ under the action of $\alpha_n$, it follows that for all small but fixed $\varepsilon > 0$, we have
\begin{align} \label{eq:firstConvergence}
\lim_{n \to \infty} d \left( \alpha_n, \frac{1}{Z_n^\varepsilon} \int_{\mathbb{S}^{d-1}} d \Omega \ \int_{A_\varepsilon} drdy \ e^{n \psi_n (r \Omega, y)} \delta_{\sqrt{1 - \frac{d}{\beta}} \Omega, 0} \right) = 0 \text{ a.s.,}    
\end{align}
where $A_\varepsilon := \left(\sqrt{1 - \frac{d}{\beta}} - \varepsilon,\sqrt{1 - \frac{d}{\beta}} + \varepsilon  \right) \times B_d (0, \varepsilon)$, and $Z_n^\varepsilon$ is a normalization constant making the second argument in the metric a probability measure. Note that the $(|| x||, y)$-dependent terms appearing in the definition of $\alpha_n$ in \cref{def:mixingProbabilityMeasure} are not present in \cref{eq:firstConvergence} since they can be set to $(\sqrt{1 - \frac{d}{\beta}}, 0)$ by concentration.

\textit{Step 2}: since the delta measure in the integrand depends only on the angular variable as an integrating variable, we form a probability density function $\rho_n^\varepsilon : \mathbb{S}^{d-1} \to [0, \infty)$ by setting
\begin{align*}
\rho_n^\varepsilon(\Omega) := \frac{1}{Z_n^\varepsilon}\int_{A_\varepsilon} dr dy \ e^{n \psi_n (r \Omega, y)} .   
\end{align*}
To apply the Laplace method, see \cite[Chapter 9, Theorem 3]{Wong2001},  we begin by manipulating the following difference
\begin{align*}
&n \left( \psi_n \left( \left( \sqrt{1 - \frac{d}{\beta}} + \frac{r}{\sqrt{n}}\right) \Omega, \frac{y}{\sqrt{n}} \right) - \psi\left( \sqrt{1 - \frac{d}{\beta}} \Omega, 0\right) \right) \\
&= \sqrt{\beta(\beta -d)} \left< \frac{S_n}{a_n \sqrt{n}}, \Omega \right> + \beta r \left< \frac{m_n}{a_n}, \Omega \right> + \beta \left< \frac{s_n}{a_n}, y \right> + n \left( \psi \left( \sqrt{1 - \frac{d}{\beta}} + \frac{r}{\sqrt{n}}, \frac{y}{\sqrt{n}} \right) - \psi\left( \sqrt{1 - \frac{d}{\beta}} , 0\right) \right) .
\end{align*}
For future use, we denote $\Delta_n (r ,y)$ to be
\begin{align*}
\Delta_n (r ,y) :=  n \left( \psi \left( \sqrt{1 - \frac{d}{\beta}} + \frac{r}{\sqrt{n}}, \frac{y}{\sqrt{n}} \right) - \psi\left( \sqrt{1 - \frac{d}{\beta}} , 0\right) \right) .   
\end{align*}
By direct computation, one can verify that the mapping $(r,y) \mapsto \psi(r,y)$ has a negative definite second derivative $D^2 [\psi]$ at the point $\left(\sqrt{1 - \frac{d}{\beta}},0 \right)$, and it follows that
\begin{align*}
&\lim_{n \to \infty}   \left( n \left( \psi_n \left( \left( \sqrt{1 - \frac{d}{\beta}} + \frac{r}{\sqrt{n}}\right) \Omega, \frac{y}{\sqrt{n}} \right) - \psi\left( \sqrt{1 - \frac{d}{\beta}} \Omega, 0\right) \right)  - \sqrt{\beta(\beta -d)} \left< \frac{S_n}{a_n \sqrt{n}}, \Omega \right> \right)   \\ &= \frac{\left< (r,y), D^2 [\psi] \left(\sqrt{1 - \frac{d}{\beta}},0 \right) (r,y) \right>}{2} \text{ a.s.}
\end{align*}
for fixed $\Omega \in \mathbb{S}^{d-1}$. We apply the appropriate change of variables in $(r,y)$ by shifting and scaling to obtain the following
\begin{align*}
\frac{n^{\frac{d + 1}{2}}\int_{A_\varepsilon} dr  dy \ e^{n \psi_n (r \Omega, y)}}{e^{n \psi \left( \sqrt{1 - \frac{d}{\beta}}, 0\right) + \sqrt{\beta(\beta -d)} \left< \frac{S_n}{a_n \sqrt{n}}, \Omega \right>}} = \int_{- \sqrt{n}\varepsilon}^{\sqrt{n} \varepsilon} dr \ \int_{B(0, \sqrt{n} \varepsilon)} dy \ e^{\beta r \left< \frac{m_n}{a_n}, \Omega \right> + \beta \left< \frac{s_n}{a_n}, y \right>}   e^{\Delta_n (r,y)}
\end{align*}
By applying the Laplace method, for sufficiently small but fixed $\varepsilon > 0$, it follows that
\begin{align*}
\lim_{n \to \infty} \frac{n^{\frac{d + 1}{2}}\int_{A_\varepsilon} dr  dy \ e^{n \psi_n (r \Omega, y)}}{e^{n \psi \left( \sqrt{1 - \frac{d}{\beta}}, 0\right) + \sqrt{\beta(\beta -d)} \left< \frac{S_n}{a_n \sqrt{n}}, \Omega \right>}} = \int_{\mathbb{R}^{d+1}} dr dy \ e^{\frac{\left< (r,y), D^2 [\psi] \left(\sqrt{1 - \frac{d}{\beta}},0 \right) (r,y) \right>}{2}} < \infty  \text{ a.s.}  
\end{align*}
for fixed $\Omega \in \mathbb{S}^{d-1}$.

\textit{Step 3}: this convergence can be strengthened to uniform convergence for $\Omega \in \mathbb{S}^{d-1}$ by the Arzela-Ascoli theorem, see \cite[Theorem 11.28]{Rudin1986}. To that end, we treat $\Omega$ as a general vector in $\mathbb{R}^d$, while also using the fact that $|| \Omega || = 1$, and we consider the uniform boundedness of the sequence 
\begin{align*}
&\left|\frac{n^{\frac{d + 1}{2}}\int_{A_\varepsilon} dr  dy \ e^{n \psi_n (r \Omega, y)}}{e^{n \psi \left( \sqrt{1 - \frac{d}{\beta}}, 0\right) + \sqrt{\beta(\beta -d)} \left< \frac{S_n}{a_n \sqrt{n}}, \Omega \right>}} \right| \\
&= \int_{- \sqrt{n}\varepsilon}^{\sqrt{n} \varepsilon} dr \ \int_{B(0, \sqrt{n} \varepsilon)} dy \ e^{\beta r \left< \frac{m_n}{a_n}, \Omega \right> + \beta \left< \frac{s_n}{a_n}, y \right>}   e^{\Delta_n (r,y)} \\
&\leq \int_{- \sqrt{n}\varepsilon}^{\sqrt{n} \varepsilon} dr \ \int_{B(0, \sqrt{n} \varepsilon)} dy \ e^{\beta |r| \frac{|| m_n ||}{a_n} + \beta \left< \frac{s_n}{a_n}, y \right>}   e^{\Delta_n (r,y)} ,
\end{align*}
and the gradient
\begin{align*}
&\left| \left| \frac{d}{d \Omega} \frac{n^{\frac{d + 1}{2}}\int_{A_\varepsilon} dr  dy \ e^{n \psi_n (r \Omega, y)}}{e^{n \psi \left( \sqrt{1 - \frac{d}{\beta}}, 0\right) + \sqrt{\beta(\beta -d)} \left< \frac{S_n}{a_n \sqrt{n}}, \Omega \right>}} \right| \right| \\
&= \left| \left| \beta \frac{m_n}{a_n}\int_{- \sqrt{n}\varepsilon}^{\sqrt{n} \varepsilon} dr \ \int_{B(0, \sqrt{n} \varepsilon)} dy \ r e^{\beta r \left< \frac{m_n}{a_n}, \Omega \right> + \beta \left< \frac{s_n}{a_n}, y \right>}   e^{\Delta_n (r,y)} \right| \right| \\
&\leq  \beta \frac{|| m_n ||}{a_n}\int_{- \sqrt{n}\varepsilon}^{\sqrt{n} \varepsilon} dr \ \int_{B(0, \sqrt{n} \varepsilon)} dy \ |r| e^{\beta |r| \frac{|| m_n ||}{a_n} + \beta \left< \frac{s_n}{a_n}, y \right>}   e^{\Delta_n (r,y)} .
\end{align*}
Again, by taking the same limiting procedure as with the Laplace method, it follows that
\begin{align*}
\lim_{n \to \infty} \sup_{\Omega \in \mathbb{S}^{d-1}}  \left|\frac{n^{\frac{d + 1}{2}}\int_{A_\varepsilon} dr  dy \ e^{n \psi_n (r \Omega, y)}}{e^{n \psi \left( \sqrt{1 - \frac{d}{\beta}}, 0\right) + \sqrt{\beta(\beta -d)} \left< \frac{S_n}{a_n \sqrt{n}}, \Omega \right>}} \right| < \infty \text{ a.s.,}   
\end{align*}
and
\begin{align*}
\lim_{n \to \infty} \sup_{\Omega \in \mathbb{S}^{d-1}} \left| \left| \frac{d}{d \Omega} \frac{n^{\frac{d + 1}{2}}\int_{A_\varepsilon} dr  dy \ e^{n \psi_n (r \Omega, y)}}{e^{n \psi \left( \sqrt{1 - \frac{d}{\beta}}, 0\right) + \sqrt{\beta(\beta -d)} \left< \frac{S_n}{a_n \sqrt{n}}, \Omega \right>}} \right| \right| < \infty  \text{ a.s.}   
\end{align*}
By the Arzela-Ascoli theorem, it follows that
\begin{align} \label{eq:uniformLaplace}
\lim_{n \to \infty} \sup_{\Omega \in \mathbb{S}^{d-1}} \left| \frac{n^{\frac{d + 1}{2}}\int_{A_\varepsilon} dr  dy \ e^{n \psi_n (r \Omega, y)}}{e^{n \psi \left( \sqrt{1 - \frac{d}{\beta}}, 0\right) + \sqrt{\beta(\beta -d)} \left< \frac{S_n}{a_n \sqrt{n}}, \Omega \right>}} - C \right| = 0 \text{ a.s.,}   
\end{align}
where we are denoting the positive finite constant $C > 0$ not depending on $\Omega$ by
\begin{align*}
C := \int_{\mathbb{R}^{d+1}} dr dy \ e^{\frac{\left< (r,y), D^2 [\psi] \left(\sqrt{1 - \frac{d}{\beta}},0 \right) (r,y) \right>}{2}}  .  
\end{align*}
\textit{Step 4}: returning to the probability density function $\rho_n^\varepsilon (\Omega)$, we rewrite the numerator and denominator as follows
\begin{align*}
\rho_n^\varepsilon(\Omega) = \frac{1}{Z_n^\varepsilon} \int_{A_\varepsilon} dr dy \ e^{n \psi_n (r \Omega, y)} &= \frac{e^{\sqrt{\beta(\beta -d)} \left< \frac{S_n}{a_n \sqrt{n}}, \Omega \right>} \frac{n^{\frac{d + 1}{2}}\int_{A_\varepsilon} dr  dy \ e^{n \psi_n (r \Omega, y)}}{e^{n \psi \left( \sqrt{1 - \frac{d}{\beta}}, 0\right) + \sqrt{\beta(\beta -d)} \left< \frac{S_n}{a_n \sqrt{n}}, \Omega \right>}}}{\int_{\mathbb{S}^{d-1}} d \Omega \ e^{\sqrt{\beta(\beta -d)} \left< \frac{S_n}{a_n \sqrt{n}}, \Omega \right>} \frac{n^{\frac{d + 1}{2}}\int_{A_\varepsilon} dr  dy \ e^{n \psi_n (r \Omega, y)}}{e^{n \psi \left( \sqrt{1 - \frac{d}{\beta}}, 0\right) + \sqrt{\beta(\beta -d)} \left< \frac{S_n}{a_n \sqrt{n}}, \Omega \right>}}}  \\
&= \frac{\frac{e^{\sqrt{\beta(\beta -d)} \left< \frac{S_n}{a_n \sqrt{n}}, \Omega \right>} \frac{n^{\frac{d + 1}{2}}\int_{A_\varepsilon} dr  dy \ e^{n \psi_n (r \Omega, y)}}{e^{n \psi \left( \sqrt{1 - \frac{d}{\beta}}, 0\right) + \sqrt{\beta(\beta -d)} \left< \frac{S_n}{a_n \sqrt{n}}, \Omega \right>}}}{\int_{\mathbb{S}^{d-1}} d \Omega \ e^{\sqrt{\beta(\beta -d)} \left< \frac{S_n}{a_n \sqrt{n}}, \Omega \right>}}}{\frac{\int_{\mathbb{S}^{d-1}} d \Omega \ e^{\sqrt{\beta(\beta -d)} \left< \frac{S_n}{a_n \sqrt{n}}, \Omega \right>} \frac{n^{\frac{d + 1}{2}}\int_{A_\varepsilon} dr  dy \ e^{n \psi_n (r \Omega, y)}}{e^{n \psi \left( \sqrt{1 - \frac{d}{\beta}}, 0\right) + \sqrt{\beta(\beta -d)} \left< \frac{S_n}{a_n \sqrt{n}}, \Omega \right>}}}{\int_{\mathbb{S}^{d-1}} d \Omega \ e^{\sqrt{\beta(\beta -d)} \left< \frac{S_n}{a_n \sqrt{n}}, \Omega \right>}}} .
\end{align*}
To clarify the following argument, we form a probability density $\rho_n : \mathbb{S}^{d-1} \to [0, \infty)$ given by
\begin{align*}
    \rho_n (\Omega) := \frac{e^{\sqrt{\beta(\beta -d)} \left< \frac{S_n}{a_n \sqrt{n}}, \Omega \right>}}{ \int_{\mathbb{S}^{d-1}} d \Omega \ e^{\sqrt{\beta(\beta -d)} \left< \frac{S_n}{a_n \sqrt{n}}, \Omega \right>}} ,
\end{align*}
and a uniformly convergent sequence of functions $g_n^\varepsilon : \mathbb{S}^{d-1} \to \mathbb{R}$ given by
\begin{align*}
    g_n^\varepsilon (\Omega) :=  \frac{n^{\frac{d + 1}{2}}\int_{A_\varepsilon} dr  dy \ e^{n \psi_n (r \Omega, y)}}{e^{n \psi \left( \sqrt{1 - \frac{d}{\beta}}, 0\right) + \sqrt{\beta(\beta -d)} \left< \frac{S_n}{a_n \sqrt{n}}, \Omega \right>}}, \ \lim_{n \to \infty} \sup_{\Omega \in \mathbb{S}^{d-1}} \left| g_n^\varepsilon (\Omega) - C \right| = 0 \text{ a.s.}
\end{align*}
In this notation, it follows that
\begin{align*}
    \rho_n^\varepsilon (\Omega) = \frac{\frac{\rho_n (\Omega) g_n^\varepsilon (\Omega)}{\int_{\mathbb{S}^{d-1}} d \Omega \ \rho_n (\Omega)}}{\frac{ \int_{\mathbb{S}^{d-1}} d \Omega \ \rho_n (\Omega) g_n^\varepsilon (\Omega)}{\int_{\mathbb{S}^{d-1}} d \Omega \ \rho_n (\Omega)}} ,
\end{align*}
which we manipulate as follows
\begin{align*}
    \left| \rho_n^\varepsilon (\Omega) - \frac{\rho_n (\Omega)}{\int_{\mathbb{S}^{d-1}} d \Omega \ \rho_n (\Omega)} \right| = \frac{\rho_n (\Omega)}{\int_{\mathbb{S}^{d-1}} d \Omega \ \rho_n (\Omega)} \left| \frac{g_n^\varepsilon (\Omega)}{\frac{ \int_{\mathbb{S}^{d-1}} d \Omega \ \rho_n (\Omega) g_n^\varepsilon (\Omega)}{\int_{\mathbb{S}^{d-1}} d \Omega \ \rho_n (\Omega)}} - 1\right| .
\end{align*}
Using \cref{eq:uniformLaplace}, it follows that
\begin{align} \label{eq:MPMasymptotic2}
    \lim_{n \to \infty} \int_{\mathbb{S}^{d-1}} d \Omega \ \left| \rho_n^\varepsilon (\Omega) - \frac{\rho_n (\Omega)}{\int_{\mathbb{S}^{d-1}} d \Omega \ \rho_n (\Omega)} \right| = 0 \text{ a.s.}
\end{align}
By combining \cref{eq:firstConvergence} and \cref{eq:MPMasymptotic2}, the result follows.
\end{proof}
\noindent
With some slight additional work, we obtain the sharp asymptotics of the finite-volume Gibbs states $\mu_n [h]$ as a corollary of both \cref{thm:SMPMlimit} and \cref{thm:MPMasymptotic}.
\begin{corollary} \label{thm:FVGSasymptotic}We have
\begin{align*}
\lim_{n \to \infty} d \left( \mu_n [h], \overline{\nu}_{\frac{S_n [h]}{a_n\sqrt{n}}}\right) = 0 \text{ a.s.,}    
\end{align*}
where $\overline{\nu}_{z}$ is the probability measure on $(\mathbb{R}^d)^\mathbb{N}$ given by
\begin{align} \label{def:mixingMeasure}
\overline{\nu}_{z} := \alpha_{z} (\nu^{\cdot, \cdot}) := \left( \int_{\mathbb{S}^{d-1}} d \Omega \ e^{\sqrt{\beta(\beta -d)} \left< \Omega, z \right>} \right)^{-1} \int_{\mathbb{S}^{d-1}} d \Omega \ e^{\sqrt{\beta(\beta -d)} \left< \Omega, z \right>} \nu_\Omega = \int_{\mathbb{S}^{d-1}} \tau_z (d \Omega) \ \nu_\Omega 
\end{align}
for $z \in \mathbb{R}^d$, where $\nu_\Omega := \nu^{\sqrt{1 - \frac{d}{\beta}}\Omega,0}$ and we recall that the single site single component marginal distributions $\nu_\Omega|_{(i,j)}$ are given by 
\begin{align} \label{eq:pureStateGaussian}
\nu_\Omega|_{(i,j)} \sim \frac{G_j(i)}{\sqrt{\beta}} + \sqrt{1 - \frac{d}{\beta}} \Omega_j , 
\end{align}
and $\tau_z$ is a probability measure on $\mathbb{S}^{d-1}$ parametrized by $z \in \mathbb{R}^d$ given by
\begin{align}
    \tau_z (d  \Omega) := \left( \int_{\mathbb{S}^{d-1}} d \Omega \ e^{ \sqrt{\beta (\beta - d)} \left< \Omega, z \right>}\right)^{-1} d \Omega \ e^{ \sqrt{\beta (\beta - d)} \left< \Omega, z \right>}
\end{align}
\end{corollary}
\begin{proof} We first remark that in this proof, the metric notation $d (\cdot , \cdot)$ will appear in three different contexts: for probabiltiy measures on $(\mathbb{R}^d)^\mathbb{N}$, probability measures on $B_{2d}(0,1)$, and for points $\phi \in (\mathbb{R}^d)^\mathbb{N}$, although the latter does not appear explicitly.

Using the mixture representation \cref{eq:mixtureRepresentation}, it follows that
\begin{align*}
    d \left( \mu_n, \overline{\nu}_{\frac{S_n}{a_n\sqrt{n}}}\right) =d \left( \alpha_n (\nu_n^{\cdot, \cdot} ), \alpha_{\frac{S_n}{a_n \sqrt{n}}} (\nu^{\cdot, \cdot})\right) ,
\end{align*}
from which we have
\begin{align*}
    d \left( \alpha_n (\nu_n^{\cdot, \cdot}), \alpha_{\frac{S_n}{a_n \sqrt{n}}} (\nu^{\cdot, \cdot})\right) &\leq d (\alpha_n (\nu_n^{\cdot, \cdot}), \alpha_n (\nu^{\cdot, \cdot})) + d \left( \alpha_n (\nu^{\cdot, \cdot}), \alpha_{\frac{S_n}{a_n \sqrt{n}}} (\nu^{\cdot, \cdot})\right) \\
    &\leq \sup_{(x,y) \in B_{2d(0,1)}} d (\nu_n^{x,y}, \nu^{x,y}) + d \left( \alpha_n (\nu^{\cdot, \cdot}), \alpha_{\frac{S_n}{a_n \sqrt{n}}} (\nu^{\cdot, \cdot})\right) .
\end{align*}
The convergence of the first term on the final line of the inequality follows from \cref{thm:SMPMlimit}. As for the second term, we begin by using \cref{thm:weakLDP} to concentrate the mixing measure $\alpha_n$ to a fixed compact set $K \subset B_{2d}(0,1)$ which contains the set of global maximizing points $M^*$ of $\psi$. It follows that 
\begin{align*}
    d \left( \alpha_n (\nu^{\cdot, \cdot}), \alpha_{\frac{S_n}{a_n \sqrt{n}}} (\nu^{\cdot, \cdot})\right)  &\leq 2 \frac{1 - \alpha_n (K)}{\alpha_n (K)} + d \left(\alpha_n \big|_K (\nu^{\cdot, \cdot}), \alpha_{\frac{S_n}{a_n \sqrt{n}}} \big|_K (\nu^{\cdot, \cdot}) \right) 
\end{align*}
where $\alpha_n \big|_K$ is the mixing probability measure $\alpha_n $ conditioned to $K$. Note that the conditioning for the asymptotic mixing measure is redundant since the measure is already concentrated on $M^*$. Using \cref{def:metricProbabilityMeasures}, \cref{eq:distributionSMCMLimit}, and some crude upper bounds, it follows that
\begin{align*}
    d (\nu^{x,y}, \nu^{x',y'}) &\leq \sup_{j \in [d]} \mathbb{E}_G |G_j(i)| \left| \sqrt{\frac{1 - || x ||^2 - || y ||^2}{d}} - \sqrt{\frac{1 - || x' ||^2 - || y' ||^2}{d}} \right| \\
    &+ || x - x'|| \\
    &+ \frac{1}{\inf_{j \in [d]} \sqrt{\mathbb{E} h_j(i)^2}}  \left( \frac{1}{C(d)}\sum_{(i,j) \in \mathbb{N} \times [d]} \frac{|h_j(i)|}{2^{i + j}} \right)|| y - y'|| .
\end{align*}
By the Kolmogorov-Khintchin test, see \cite[Theorem 2.5.6]{Durrett2019}, it follows that 
\begin{align*}
    \sum_{(i,j) \in \mathbb{N} \times [d]} \frac{|h_j(i)|}{2^{i + j}} < \infty \text{ a.s.,}
\end{align*}
and the mapping
\begin{align*}
    K \ni (x,y) \mapsto \sqrt{\frac{1 - || x ||^2 - || y ||^2}{d}} 
\end{align*}
is Lipschitz. Applying \cref{thm:MPMasymptotic}, it follows that 
\begin{align*}
    \lim_{n \to \infty} d \left(\alpha_n \big|_K (\nu^{\cdot, \cdot}), \alpha_{\frac{S_n}{a_n \sqrt{n}}} \big|_K (\nu^{\cdot, \cdot}\right) = 0 \text{ a.s.,} 
\end{align*}
and collecting together the other vanishing upper-bounds, the result follows. 
\end{proof}
\noindent
In the above we introduced the probability measure $\tau_z$ on $\mathbb{S}^{d-1}$ to isolate and distinguish the relevant angular part of the limit of the mixture measure $\alpha_z$ which is a probability measure on $M^*$.
\subsubsection{Overlap distributions} The asymptotics of the overlap distributions $R_n^{a,b} (\mu_n[h] \otimes \mu_n[h])$ are obtained in the same way in two steps as for the finite-volume Gibbs states. The mixture probability measures $\alpha_n[h]$ plays the same role, and we can apply \cref{thm:MPMasymptotic} in the same way. As for the non-mixing part, we have the following analogous result to \cref{thm:SMPMlimit} adapted to overlap distributions.
\begin{lemma} \label{thm:overlapSMPM}
We have
\begin{align*}
\lim_{n \to \infty} \sup_{(x^a,y^a), (x^b,y^b) \in B_{2d}(0,1) } d \left( {R_n^{a,b}} (\nu_n^{x^a,y^a} [h] \otimes \nu_n^{x^b,y^b} [h]), \delta_{\left< x^a, x^b\right> + \left< y^a, y^b\right> }  \right) = 0 \text{ a.s.}    
\end{align*}
\end{lemma}
\begin{proof} See \cite[Lemma 5.1]{KoKu2025a}. Note that the metric $d(\cdot, \cdot)$ appearing in this result is the bounded Lipschitz metric for probability measures on $[-1,1]$
\end{proof}
\noindent
Now we can proceed as in the proof of \cref{thm:FVGSasymptotic}. By applying \cref{thm:overlapSMPM} together with \cref{thm:MPMasymptotic}, we have the analogous result to \cref{thm:FVGSasymptotic}.
\begin{corollary} \label{thm:overlapAsymptotics}
We have
\begin{align*}
\lim_{n \to \infty} d \left( {R_n^{a,b}} \left( \mu_n[h] \otimes \mu_n[h] \right), \rho_{\left| \left| \frac{S_n [h]}{a_n \sqrt{n}} \right| \right|}\right) = 0 \text{ a.s.},   
\end{align*}
where, to be explicit, we have
\begin{align}
\rho_R := \int_{\mathbb{S}^{d-1}} \alpha_{R e_1} (d \Omega^a) \int_{\mathbb{S}^{d-1}} \alpha_{R e_1} (d \Omega^b) \ \delta_{(1 - \frac{d}{\beta}) \left< \Omega^a, \Omega^b \right>} ,
\end{align}
where $R \geq 0$, $e_1 \in \mathbb{S}^{d-1}$ is arbitrary, and 
\begin{align}
\alpha_{R e_1} (d \Omega) :=   \frac{e^{\sqrt{\beta(\beta -d)} R \left< \Omega, e_1 \right>}}{\int_{\mathbb{S}^{d-1}} d \Omega \ e^{\sqrt{\beta(\beta -d)} R \left< \Omega, e_1 \right>}} \ d \Omega .
\end{align}
\end{corollary}
In this proof, there will be two instance of the metric notation $d (\cdot, \cdot)$: one for probability measures on $[-1,1]$, and one for probability measures on  $B_{2d}(0,1)$.

\begin{proof} By the mixture representation \cref{eq:mixtureRepresentation}, it follows that
\begin{align*}
    R_n^{a,b} (\mu_n \otimes \mu_n)  = \int_{B_{2d} (0,1)} \alpha_n (dx dy) \int_{B_{2d}(0,1)} \alpha_n (dx' dy') R_n^{a,b} \left(\nu_n^{x,y} \otimes \nu_n^{x',y'} \right) .
\end{align*}
To continue, we use the following inequality for the overlaps
\begin{align*}
    &d \left(\int_{B_{2d} (0,1)} \alpha_n (dx dy) \int_{B_{2d}(0,1)} \alpha_n (dx' dy')  R_n^{a,b} (\nu_n^{x,y} \otimes \nu_n^{x',y'}), \int_{B_{2d} (0,1)} \alpha_n (dx dy) \int_{B_{2d}(0,1)} \alpha_n (dx' dy') \delta_{\left< x,x'\right> + \left< y,y' \right>}\right) \\ &\leq \sup_{(x,y), (x',y') \in B_{2d}(0,1)} d \left( R_n^{a,b} (\nu_n^{x,y} \otimes \nu_n^{x',y'}), \ \delta_{\left< x,x'\right> + \left< y,y'\right>} \right) 
\end{align*}
and the following inequality for the mixture probability measures
\begin{align*}
    d \left( \alpha_n \otimes \alpha_n, \alpha_{\frac{S_n}{a_n\sqrt{n}}} \otimes \alpha_{\frac{S_n}{a_n\sqrt{n}}} \right) \leq 2 d \left( \alpha_n, \alpha_{\frac{S_n}{a_n \sqrt{n}}}\right) .
\end{align*}
Now, by using \cref{thm:overlapSMPM} and \cref{thm:MPMasymptotic} along with the two inequalities above, it follows that
\begin{align*}
    \lim_{n \to \infty}d \left( R_n^{a,b} (\mu_n \otimes \mu_n), \int_{B_{2d} (0,1)} \alpha_{\frac{S_n}{a_n \sqrt{n}}} (dx dy) \int_{B_{2d}(0,1)} \alpha_{\frac{S_n}{a_n \sqrt{n}}} (dx' dy') \delta_{\left< x,x'\right> + \left< y,y' \right>}  \right) = 0 ,
\end{align*}
from which the result follows by rewriting this result in the given notation.
\end{proof}
\noindent
\subsubsection{Empirical metastates}
For the empirical metastates $\overline{\kappa}_N [h]$, we will use a method inspired by the functional central limit theorem, and recast the empirical metastates asymptotically as \textit{path space functionals} on a suitable space. To that end, we define the \textit{linear interpolation} $S_N [h] : [0,1] \to \mathbb{R}^d$ of the sequence $\{S_n [h]\}_{n=0}^N$, where $S_0 [h] := 0$, to be given by
\begin{align} \label{eq:linearInterpolation}
S_N[h](t) := S[h]_{\lfloor N t\rfloor} + (Nt - \lfloor Nt\rfloor) h (\lfloor N t\rfloor + 1) ,
\end{align}
where $\lfloor \cdot \rfloor$ is the integer part of the argument. It is clear that
\begin{align*}
S_N [h] \left(\frac{n}{N} \right) = S_n [h] ,
\end{align*}
which justifies the term interpolation. 

Using \cref{thm:FVGSasymptotic}, we know that the empirical metastate is asymptotically equivalent to the following metastate object
\begin{align} \label{eq:empiricalMetastate2}
    \frac{1}{N} \sum_{n=1}^N \delta_{\overline{\nu}_{\frac{S_n}{a_n \sqrt{n}}}} .
\end{align}
We now use both the, yet to be introduced, \textit{piecewise constant interpolation}, and the linear interpolation of the random walk to obtain the following sharp asymptotic result for the empirical metastates. 
\begin{lemma} \label{thm:empiricalAsymptotic}
If 
\begin{align*}
\lim_{N \to \infty} \frac{\sqrt{2 \ln \ln N}}{a_N} \sup_{t \in [\varepsilon,1]}\left| \frac{a_N}{a_{\lfloor  N t \rfloor}} - 1 \right| = 0 
\end{align*}
for any $\varepsilon > 0$, then it follows that
\begin{align*}
\lim_{N \to \infty} d \left(  \overline{\kappa}_N [h], \ \int_0^1 dt \ \delta_{\overline{\nu}_{\frac{S_N [h] (t)}{a_N \sqrt{N} \sqrt{t}}}}\right) = 0  \text{ a.s.}    
\end{align*}
\end{lemma}
\begin{proof} This proof will consist of a series of asymptotic approximations involving the general asymptotics of finite-volume Gibbs states \cref{thm:FVGSasymptotic}, a comparison of the linear interpolation \cref{eq:linearInterpolation} and the piecewise constant interpolation \cref{eq:piecewiseConstantInterpolation}, and a suitable approximation of the slowly varying part of this problem. In this proof, the metric notation will be used for the bounded Lipschitz metric for both probability measures on $(\mathbb{R}^d)^\mathbb{N}$, and for probability measures on probability measures on $(\mathbb{R}^d)^\mathbb{N}$. It is important to use the bounded Lipschitz metric for this proof in particular, since many of the inequalities concerning metrics do not hold for other probability metrics.

\textit{Step 1}: we note the following trivial inequality which leads to \cref{eq:empiricalMetastate2}
\begin{align*}
    d \left( \overline{\kappa}_N, \frac{1}{N} \sum_{n=1}^N \delta_{\overline{\nu}_{\frac{S_n}{a_n \sqrt{n}}}} \right) \leq \frac{1}{N} \sum_{n=1}^N d \left( \mu_n, \overline{\nu}_{\frac{S_n}{a_n \sqrt{n}}}\right) .
\end{align*}
By \cref{thm:FVGSasymptotic}, the right hand side is the Cesaro sum of a sequence vanishing as $N \to \infty$, and thus the left hand side is also vanishing in the limit as $N \to \infty$. 

\textit{Step 2}: consider the piecewise constant interpolation $\tilde{S}_N : [0,1] \to \mathbb{R}^d$ of the sequence $\{ S_n \}_{n=0}^N$ given by
\begin{align} \label{eq:piecewiseConstantInterpolation}
\tilde{S}_N (t) := S_{\lfloor N t\rfloor} . 
\end{align}
For the piecewise constant interpolation, we can directly compute that
\begin{align*}
\int_0^1 dt \ \delta_{\overline{\nu}_{\frac{\tilde{S}_N (t)}{a_{\lfloor N t\rfloor} \sqrt{\lfloor N t\rfloor}}}} =  \sum_{n=0}^{N-1} \int_{\frac{n}{N}}^{\frac{n+1}{N}} dt \  \delta_{\overline{\nu}_{\frac{S_n}{a_n \sqrt{n}}}}= \frac{1}{N} \sum_{n=0}^{N-1} \delta_{\overline{\nu}_{\frac{S_n}{a_n \sqrt{n}}}} ,
\end{align*}
and for the linear interpolation \cref{eq:linearInterpolation}, we can directly compute that
\begin{align*}
\int_0^1 dt \ \delta_{\overline{\nu}_{\frac{S_N (t)}{a_{\lfloor N t\rfloor} \sqrt{\lfloor N t\rfloor}}}} = \sum_{n=0}^{N-1} \int_{\frac{n}{N}}^{\frac{n+1}{N}} dt \ \delta_{\overline{\nu}_{\frac{S_n + (N t - n) h (n+1)}{a_n \sqrt{n}}}} =  \frac{1}{N} \sum_{n=0}^{N-1}   \int_0^1 dt \ \delta_{\overline{\nu}_{\frac{S_n}{a_n \sqrt{n}} + t \frac{h(n + 1)}{a_n \sqrt{n}}}} ,   
\end{align*}
where we set $a_0 \sqrt{0} := \infty$. The piecewise constant interpolation can be compared with the empirical metastate as follows
\begin{align*}
d \left( \frac{1}{N} \sum_{n=1}^N \delta_{\overline{\nu}_{\frac{S_n}{a_n \sqrt{n}}}}, \ \frac{1}{N} \sum_{n=0}^{N-1} \delta_{\overline{\nu}_{\frac{S_n}{a_n \sqrt{n}}}} \right) \leq \frac{2}{N},     
\end{align*}
and the piecewise constant interpolation and the linear interpolation can be compared as follows
\begin{align*}
d \left(\int_0^1 dt \ \delta_{\overline{\nu}_{\frac{\tilde{S}_N (t)}{a_{\lfloor N t\rfloor} \sqrt{\lfloor N t\rfloor}}}}, \  \int_0^1 dt \ \delta_{\overline{\nu}_{\frac{S_N (t)}{a_{\lfloor N t\rfloor} \sqrt{\lfloor N t\rfloor}}}}\right) \leq \frac{1}{N} \sum_{n=1}^{N-1} \int_0^1 dt \ d \left(\overline{\nu}_{\frac{S_n}{a_n \sqrt{n}}} , \ \overline{\nu}_{\frac{S_n}{a_n \sqrt{n}} + t \frac{h(n + 1)}{a_n \sqrt{n}}} \right) .    
\end{align*}
By \cref{thm:FVGSasymptoticRegularity}, in particular \cref{eq:finiteVolumeLipschitz}, which appears later in this manuscript, we have
\begin{align*}
d \left(\overline{\nu}_{\frac{S_n}{a_n \sqrt{n}}} , \ \overline{\nu}_{\frac{S_n}{a_n \sqrt{n}} + t \frac{h(n + 1)}{a_n \sqrt{n}}} \right) \leq \sqrt{2 (\beta(\beta -d))} t \frac{|| h(n+1)||}{a_n \sqrt{n}} ,
\end{align*}
from which it follows that
\begin{align*}
d \left(\int_0^1 dt \ \delta_{\overline{\nu}_{\frac{\tilde{S}_N (t)}{a_{\lfloor N t\rfloor} \sqrt{\lfloor N t\rfloor}}}}, \  \int_0^1 dt \ \delta_{\overline{\nu}_{\frac{S_N (t)}{a_{\lfloor N t\rfloor} \sqrt{\lfloor N t\rfloor}}}}\right) \leq \sqrt{\frac{\beta(\beta -d)}{2}}\frac{1}{N} \sum_{n=1}^{N-1}  \frac{|| h(n+1)||}{a_n \sqrt{n}} .    
\end{align*}
Now, we use the trivial esetimate
\begin{align*}
\frac{1}{N} \sum_{n=1}^{N-1}  \frac{|| h(n+1)||}{a_n \sqrt{n}} \leq \frac{1}{a_1N^{\frac{1}{4}}} \sum_{n= 1}^{N-1} \frac{|| h(n+1)||}{n^{\frac{5}{4}}} .    
\end{align*}
We rewrite the sum as
\begin{align*}
\sum_{n= 1}^{N-1} \frac{|| h(n+1)||}{n^{\frac{5}{4}}}    = \sum_{n=1}^{N-1} \frac{|| h(n+1)|| - \mathbb{E} || h(n+1)||}{n^{\frac{5}{4}}} + \sum_{n=1}^{N-1} \frac{\mathbb{E} || h(n+1)||}{n^{\frac{5}{4}}} . 
\end{align*}
Using the Kolmogorov-Khintchin test, we see that 
\begin{align*}
\left| \sum_{n=1}^{\infty} \frac{|| h(n+1)|| - \mathbb{E} || h(n+1)||}{n^{\frac{5}{4}}} \right| < \infty \ \text{ a.s.,}    
\end{align*}
and the second sum in the rewritten sum is trivially finite in the limit as $N \to \infty$. It follows that 
\begin{align*}
\lim_{N \to \infty} \frac{1}{N} \sum_{n=1}^{N-1}  \frac{|| h(n+1)||}{a_n \sqrt{n}} = 0 \text{ a.s.}    
\end{align*}
This first chain of arguments shows that
\begin{align*}
\lim_{N \to \infty} d \left( \frac{1}{N} \sum_{n=1}^N \delta_{\overline{\nu}_{\frac{S_n}{a_n \sqrt{n}}}}, \int_0^1 dt \ \delta_{\overline{\nu}_{\frac{S_N (t)}{a_{\lfloor N t\rfloor} \sqrt{\lfloor N t\rfloor}}}} \right) = 0 \text{ a.s.}
\end{align*}
\textit{Step 3}: we make use of \cref{thm:FVGSasymptoticRegularity} again to obtain
\begin{align*}
d \left( \int_0^1 dt \ \delta_{\overline{\nu}_{\frac{S_N (t)}{a_N \sqrt{N} \sqrt{t}}}}, \int_0^1 dt \ \delta_{\overline{\nu}_{\frac{S_N (t)}{a_{\lfloor N t\rfloor} \sqrt{\lfloor N t\rfloor}}}} \right)  &\leq  \int_0^1 dt \ d \left( \overline{\nu}_{\frac{S_N (t)}{a_N \sqrt{N} \sqrt{t}}},  \overline{\nu}_{\frac{S_N (t)}{a_{\lfloor N t\rfloor} \sqrt{\lfloor N t\rfloor}}}\right) \\ &\leq 2 \varepsilon + \sqrt{2 (\beta(\beta -d))}\int_\varepsilon^1 dt \left| \left|  \frac{S_N (t)}{a_N \sqrt{N} \sqrt{t}} -  \frac{S_N (t)}{a_{\lfloor N t\rfloor} \sqrt{\lfloor N t\rfloor}} \right| \right| .
\end{align*}
for any $1 > \varepsilon > 0$. We focus on the integral 
\begin{align*}
&\int_\varepsilon^1 dt \left| \left|  \frac{S_N (t)}{a_N \sqrt{N} \sqrt{t}} -  \frac{S_N (t)}{a_{\lfloor N t\rfloor} \sqrt{\lfloor N t\rfloor}} \right| \right| \\ &= \int_\varepsilon^1 dt \left| \left|  S_N (t)\right| \right| \left| \frac{a_N \sqrt{N} \sqrt{t} - a_{\lfloor N t\rfloor} \sqrt{\lfloor N t\rfloor}}{a_N \sqrt{N} \sqrt{t} a_{\lfloor N t\rfloor} \sqrt{\lfloor N t\rfloor}}\right| \\
&= \int_\varepsilon^1 dt \left| \left|  S_N (t)\right| \right| \left| \frac{ \sqrt{N} \sqrt{t} - \frac{a_{\lfloor N t\rfloor}}{a_N} \sqrt{\lfloor N t\rfloor}}{\sqrt{N} \sqrt{t} a_{\lfloor N t\rfloor} \sqrt{\lfloor N t\rfloor}}\right| \\
&\leq  \int_\varepsilon^1 dt \left| \left|  S_N (t)\right| \right| \left| \frac{ \sqrt{N} \sqrt{t} - \sqrt{\lfloor N t\rfloor}}{\sqrt{N} \sqrt{t} a_{\lfloor N t\rfloor} \sqrt{\lfloor N t\rfloor}}\right| + \int_\varepsilon^1 dt \left| \left|  S_N (t)\right| \right| \left| \frac{1 - \frac{a_{\lfloor N t \rfloor}}{a_N}}{\sqrt{N} a_N \sqrt{t} \frac{a_{\lfloor N t \rfloor}}{a_n}}\right| \\
&= \int_\varepsilon^1 dt \left| \left|  \frac{S_N(t)}{N} \right| \right| \left| \frac{\sqrt{N} \sqrt{t} - \sqrt{\lfloor N t\rfloor}}{\sqrt{t} a_{\lfloor N t\rfloor} \frac{\sqrt{\lfloor N t\rfloor}}{\sqrt{N}}}\right| + \int_\varepsilon^1 dt \left| \left|  \frac{S_N (t)}{\sqrt{2 N \ln \ln N}}\right| \right| \left| \frac{\frac{\sqrt{2 \ln \ln N}}{a_N} \left( 1 - \frac{a_{\lfloor N t \rfloor}}{a_N} \right)}{\sqrt{t} \frac{a_{\lfloor N t \rfloor}}{a_N}}\right| .
\end{align*}
For the first term on the right hand side, we have
\begin{align*}
\int_\varepsilon^1 dt \left| \left|  \frac{S_N(t)}{N} \right| \right| \left| \frac{\sqrt{N} \sqrt{t} - \sqrt{\lfloor N t\rfloor}}{\sqrt{t} a_{\lfloor N t\rfloor} \frac{\sqrt{\lfloor N t\rfloor}}{\sqrt{N}}}\right| \leq  \frac{1 - \varepsilon}{a_1 \sqrt{\varepsilon} \sqrt{\varepsilon - \frac{1}{N}}} \sup_{t \in [0,1]} \left| \left| \frac{S_N (t)}{N} \right|\right| .
\end{align*}
For the second term, we have
\begin{align*}
\int_\varepsilon^1 dt \left| \left|  \frac{S_N (t)}{\sqrt{2 N \ln \ln N}}\right| \right| \left| \frac{\frac{\sqrt{2 \ln \ln N}}{a_N} \left( 1 - \frac{a_{\lfloor N t \rfloor}}{a_N} \right)}{\sqrt{t} \frac{a_{\lfloor N t \rfloor}}{a_N}}\right| \leq  \frac{K(1 - \varepsilon)}{\sqrt{\varepsilon}} \sup_{t \in [\varepsilon,1]} \left| \frac{\sqrt{2 \ln \ln N}}{a_N} \left(1 - \frac{a_N}{a_{\lfloor N t \rfloor}} \right)\right| ,
\end{align*}
where $K > 0$ is a random upper bound appearing from the functional law of the iterated logarithm \cref{thm:strassenLIL}. The result now follows by first letting $N \to \infty$ and then letting $\varepsilon \to^+ 0$.
\end{proof}
\noindent
To understand better the condition
\begin{align*}
    \lim_{N \to \infty} \frac{\sqrt{2 \ln \ln N}}{a_N} \sup_{t \in [\varepsilon,1]}\left| \frac{a_N}{a_{\lfloor  N t \rfloor}} - 1 \right| = 0 
\end{align*}
for any $\varepsilon > 0$, note that condition is redundant for super-loglog scaling. For loglog scaling, the condition is equivalent to stating that
\begin{align*}
    \lim_{N \to \infty} \sup_{t \in [\varepsilon,1]} \left| 1 - \frac{a_N}{a_{\lfloor N t \rfloor}} \right| = 0 
\end{align*}
for any $\varepsilon > 0$, which is equivalent to stating that $a_N$ is a slowly varying in a compact uniform way. For sub-loglog scaling, the condition is equivalent to stating that $a_N$ is both slowly varying in a compact uniform way, and satisfies an asymptotic rate of vanishing given by the condition itself.
\subsection{Limit theorems for random walks}
In the previous subsection, we showed that asymptotics of the finite-volume Gibbs states $\mu_n [h]$ and overlap distributions $R_n^{a,b} (\mu_n[h] \otimes \mu_n[h])$ depend explicitly on the random walk $S_n [h]$ in \cref{thm:FVGSasymptotic} and \cref{thm:overlapAsymptotics}, while the empirical metastates $\overline{\kappa}_N [h]$ depend explicitly on the linear interpolation of the random walk $S_N [h] (\cdot)$. In this subsection, we will provide the necessary results and some proofs of limit results of these objects in anticipation of their applications to prove the main limit theorems for the various states and metastates in this paper.
\subsubsection{Functional random walks}
We will begin with limit theorems concerning functional random walks, and the results for regular random walks will follow as corollaries. Recall that
\begin{align*}
    S_n [h] = \sum_{i=1}^n h(i) ,
\end{align*}
and $S_N [h] (\cdot)$ is the linear interpolation of $S_n$ for $N$ points as presented in \cref{eq:linearInterpolation}.

The first result, \textit{Strassen's functional law of the iterated logarithm}, see \cite{Strassen1964}, captures the correct scale at which the fluctuations of a centered functional random walk exist almost surely on.
\begin{lemma}[Strassen's functional law of the iterated logarithm] \label{thm:strassenLIL}If $\mathbb{E} || h(i) ||^2 < \infty$, then it follows that
\begin{align*}
    \frac{S_N [h] (\cdot)}{\sqrt{2 N \log \log N}} \text{ is relatively compact a.s.,}
\end{align*}
and
\begin{align*}
    \mathcal{CP} \left( \frac{S_N [h] (\cdot)}{\sqrt{2 N \log \log N}}\right) = \left\{ f \in C_0 ([0,1]) : f \text{ is absolutely continuous}, \ \int_0^1 dt \ \left< \dot{f}(t), \Sigma^{-1} \dot{f}(t)  \right> \leq 1 \right\} \text{ a.s.}
\end{align*}
\begin{proof}
See \cite[Theorem 8.5]{Ledoux1991}.    
\end{proof}
\end{lemma}
\noindent
Strassen's theorem is sufficient to understand the super-loglog and loglog scaling regimes, but we will resort to using \textit{strong approximation} to understand the sub-loglog scaling regime. For strong approximation, the fastest possible rate of convergence one can achieve requires finite exponential moments, and this type of strong approximation result is due to Komlós, Major, and Tusnády, see \cite{Komlos1975}. For the purposes of this manuscript, we need slightly stronger assumptions on the randomness $h$ than finite second moments, but far weaker assumptions than finite exponential moment. For a review on Gaussian strong approximation theorems with different assumptions, we refer to \cite{Zaitsev2013}. We present the relevant strong approximation result below.
\begin{lemma}[Strong approximation] \label{thm:einmahlStrongApproximation}
If $\mathbb{E} || h(i)||^2  (\log || h(i)||)^2 < \infty$, then there exists a strong approximation of $S_N [h](\cdot)$ given by a Brownian motion $W (\cdot)$ with covariance $\Sigma$ on $[0, \infty)$ such that

    \begin{align*}
    \lim_{N \to \infty} \frac{\sup_{t  \in [0,1]} \left| \left| S_N (t) - W (Nt)\right| \right|}{\sqrt{N}} = 0 \text{ a.s.,}
\end{align*}
where we abuse notations by writing $S_N (\cdot)$ for a random variable with the same distribution as $S_N [h] (\cdot)$. 
\end{lemma}
\begin{proof}
We will use \cite[Corollary (2.2)]{Einmahl2009} with the choice
\begin{align*}
    c_n := \frac{\sqrt{n}}{ (\log \log n)^{\frac{1}{4}}} .
\end{align*}
It is straightforward to verify that $c_n$ satisfies the conditions given in \cite[Eq. (2.1), Eq. (2.2), Eq. (2.3)]{Einmahl2009} from which it follows that 
\begin{align*}
    \lim_{N \to \infty} \frac{\sup_{t  \in [0,1]} \left| \left| S_N (t) - W (Nt) \right| \right|}{\sqrt{N}} = 0 \text{ a.s.}
\end{align*}
\end{proof}
\noindent
Note that strong approximation of this type does not say anything about the joint random variable $(h, S_N (\cdot))$, and thus the finer structure and dependence of the limit on the distribution of $h$ is lost. Since we will also need results of this type, we present one more strong approximation theorem using the \textit{Skorohod coupling}. 
\begin{lemma}[Skorohod coupling] \label{thm:skorohodCoupling} If $\mathbb{E} || h(i)||^2 < \infty$, then there exists a possibly richer probability space $(\Omega', \mathbb{P}', \mathcal{F}')$ such that
\begin{align*}
    \lim_{N \to \infty} \left( h', \frac{S'_N (\cdot)}{\sqrt{N}}\right) = (h', B (\cdot)) \ \mathbb{P}'\text{-a.s.,}
\end{align*}
where $h$ and $h'$ have the same distribution, $S_N$ and $S_N'$ have the same distribution, and $B$ is a Brownian motion with covariance $\Sigma$ independent of $h'$.
\end{lemma}
\begin{proof} We use the Skorohod coupling, see \cite[Theorem 17.57]{Klenke2020}, with the functional central limit theorem, and the result follows.
\end{proof}
\noindent
In the following result, we will deduce the cluster points of the functional random walks for the various scaling regimes using the previous results. For the super-loglog and loglog scaling regimes, Strassen's law of the iterated logarithm is sufficient to prove our claims. For the sub-loglog scaling regime, we will first use strong approximation, and then subsequently prove the limit points results for the scaled Brownian motion.  
\begin{lemma} \label{thm:functionalLimits}
If
\begin{align*}
\lim_{N \to \infty}  \frac{a_N}{\sqrt{2 \log \log N}} =\infty ,
\end{align*}
then it follows that
\begin{align*}
\left( \frac{S_N [h] (\cdot)}{a_N\sqrt{N}}\right) \text{ is relatively compact a.s.,}    
\end{align*}
and
\begin{align*}
\mathcal{C} \mathcal{P} \left( \frac{S_N [h] (\cdot)}{a_N \sqrt{N}} \right) := \left\{0 \right\} \text{ a.s.}      
\end{align*}
If 
\begin{align*}
\lim_{N \to \infty} \frac{a_{N}}{\sqrt{2 \log \log N}}  = 1 ,   
\end{align*}
then it follows that
\begin{align*}
\left( \frac{S_N [h] (\cdot)}{a_N\sqrt{N}}\right) \text{ is relatively compact a.s.,}    
\end{align*}
and
\begin{align*}
\mathcal{C} \mathcal{P} \left( \frac{S_N [h] (\cdot)}{a_N \sqrt{N}} \right) = \left\{ f \in C_0 ([0,1]) : \text{f is absolutely continuous}, \ \int_0^1 dt \ \left< \dot{f}(t), \Sigma^{-1}  \dot{f}(t) \right> \leq 1 \right\} \text{ a.s.}      
\end{align*}
If $\mathbb{E} || h (i)||^2 (\log_+ || h(i)||)^2 < \infty$ and
\begin{align*}
\lim_{N \to \infty} \frac{a_N}{\sqrt{2 \log \log N}} = 0 , 
\end{align*}
then it follows that
\begin{align*}
\mathcal{C} \mathcal{P} \left( \frac{S_N [h] (\cdot)}{a_N \sqrt{N}} \right) = C_0 ([0,1]) \text{ a.s.} 
\end{align*}
\end{lemma}
\begin{proof} The first two claims are directly corollaries of \cref{thm:strassenLIL}.

For the third claim, we begin by using \cref{thm:einmahlStrongApproximation}, which is now valid due to the additional regularity provided by the assumptions in the third claim. Since we wish to apply strong approximation in this form, we note the statement
\begin{align*}
    \mathbb{P} \left( \mathcal{CP} \left(\frac{S_N (\cdot)}{a_N \sqrt{N}} \right) = A \right) = 1
\end{align*}
for some deterministic set $A$, is an event which only depends on the distribution of $S_N (\cdot)$. As such, if we abuse notations and denote $S_N (\cdot)$ to be the version of the original functional random walk which now exists together with a Brownian motion $B$ on a possibly enriched probability space, then by using \cref{thm:einmahlStrongApproximation}, it follows that
\begin{align*}
    \mathcal{CP} \left(\frac{S_N (\cdot)}{a_N \sqrt{N}} \right) = \mathcal{CP} \left( \frac{B ( N\cdot)}{a_N \sqrt{N}}\right) \text{ a.s.,}
\end{align*}
which shows that
\begin{align*}
    \mathbb{P} \left( \mathcal{CP} \left(\frac{S_N (\cdot)}{a_N \sqrt{N}} \right) = A \right) = 1 \iff \mathbb{P} \left( \mathcal{CP} \left( \frac{B (N \cdot)}{a_N \sqrt{N}}\right) = A \right) = 1  \ ,
\end{align*}
where we again emphasize that $\mathbb{P}$ on the right-hand side of the equivalence is a probability measure on a possibly enriched probability space containing the Brownian motion. It is thus sufficient to prove the claim for the scaled Brownian motion. To that end, we first note that
\begin{align*}
    \mathcal{CP} \left( \frac{B (N\cdot)}{a_N \sqrt{N}}\right) \subset C_0 ([0,1]) \text{ a.s.}
\end{align*}
is immediate by definition. For the other inclusion, we first note that
\begin{align*}
     C_0 ([0,1]) \subset \mathcal{CP} \left( \frac{\Sigma^{-\frac{1}{2}}B (N \cdot)}{a_N \sqrt{N}}\right) \text{ a.s.,}
\end{align*}
is equivalent to 
\begin{align*}
   C_0 ([0,1]) \subset \mathcal{CP} \left( \frac{B (N \cdot)}{a_N \sqrt{N}}\right) \text{ a.s.}
\end{align*}
The second form is more convenient to work with since $\Sigma^{-\frac{1}{2}} B (\cdot)$ is now a standard Brownian motion, and we will denote
\begin{align*}
    W(Nt) := \Sigma^{- \frac{1}{2}} B(N t).
\end{align*}
By separability, for any countable collection of polynomials $P$ satisfying $p(0) = 0$ for $p \in P$, and we will prove that
\begin{align*}
    P \subset \mathcal{CP} \left( \frac{B (N \cdot)}{a_N \sqrt{N}}\right) \text{a.s.}
\end{align*}
The inclusion then follows since the set on the left-hand side of the inclusion is dense in $C_0 ([0,1])$ almost surely. For the proof, we will not need any other properties of the polynomials other than  $p \in C_0 ([0,1])$ and $\int_0^1 dt \ || \dot{p} (t)||^2 < \infty$, so the proof will focus on showing that any general $\phi \in C_0 ([0,1])$ which satisfies $\int_0^1  dt \ ||\dot{\phi} (t)||^2 < \infty$ can occur as a limit point almost surely. 

To prove that any path $\phi$ with finite Brownian rate $I(\phi)$ given by 
\begin{align*}
    I(\phi) :=  \int_0^1 dt \ || \dot{\phi} (t)||^2
\end{align*}
occurs as a limit point, we will 
look at the super-exponentially thinned subsequence 
$(\xi_{N_m})_{m\in \mathbb{N}}$ of path in  $C_0 ([0,1])$ given by
\begin{align*}
    \xi_{N_m} (t) := \frac{W(N_mt)}{a_{N_m} \sqrt{N_m}} ,  
\end{align*}
where $(N_m)_{m \in \mathbb{N}}$ are super-exponentially growing spacings 
\begin{align*}
    N_m := m^m .
\end{align*}
Let us give the essential ideas before going into technical details. 
To deal with the dependence between subsecutive paths $\xi_{N_{m-1}}$ and $\xi_{N_m}$ we strip away the first ("repeating", or "overlapping") part of the path from $\xi_{N_m}$. Employing Strassen's functional LIL theorem we can restrict the set of limiting paths of $\xi_{N_{m-1}}$ in supnorm, and keep down the contributions of this first part. 
This allows us to show that the appropriately defined second "fresh" part of $\xi_{N_m}$ dominates.
Then a Borel-Cantelli argument is used to show that the limiting points of these second parts hit balls around $\phi$ infinitely often with probability one. 
Let describe the full details of this path surgery later, but now explain first the application of the Borel-Cantelli lemma for the hitting 
of the balls of these second parts of the paths, as it is the novel part of our proof compared to the situation in the standard scaling.

In this argument there comes the part where the non-summability of the sequence of probabilities 
of the type
\begin{align}
\label{l100}
\mathbb{P}\left(b_m W_{[0,1]}\in B_{\infty} \left(\phi,\frac{\varepsilon}{2} \right)\right)
\end{align}
with $b_m$ given by
\begin{align*}
    b_m := \frac{\sqrt{N_m - N_{m-1}}}{a_{N_m} \sqrt{N_m}} \leq \frac{1}{a_{N_m}} 
\end{align*}
going to zero, but sufficiently slowly must be shown. 

We will derive an asymptotic lower bound
$1/m$ on \cref{l100}.  
For this we use the large deviation lower bound for the open balls w.r.t supnorm
$B_\infty(\phi, \frac{\varepsilon}{2})$ around 
an absolutely continuous function $\phi$ with finite Brownian rate which is obtained
from Schilder's theorem for Brownian motion. It takes the form 
\begin{align*}
\liminf_{m \to \infty} b_m^2\log \mathbb{P} \left(b_m W_{[0,1]}\in B_{\infty} \left(\phi,\frac{\varepsilon}{2} \right) \right)
\geq -\inf_{\psi\in B_{\infty}(\phi,\frac{\varepsilon}{2})}I(\psi)
\geq - I(\phi)
\end{align*}
where the last step is obtained by upper bounding the $\inf$ by the value at $\phi$. 
This gives that for any fixed 
finite $\delta>0$ we have that, except for finitely many $m$, 
\begin{align*}
\mathbb{P} \left( W_{[0,1]} \in \frac{1}{b_m} B_{\infty} \left(\phi,\frac{\varepsilon}{2} \right) \right)
\geq \exp \left(- r_m^2 I(\phi)(1+\delta) \right) ,
\end{align*}
where we have introduced
\begin{align*}
    r_m := \frac{1}{b_m} = a_{N_m}\sqrt{\frac{N_m}{N_m - N_{m-1}}} .
\end{align*}
for convenience. We can directly compute
\begin{align*}
    \frac{r_m^2}{\log m} = \frac{a_{N_m}^2}{ \log m}\frac{N_m}{N_m - N_{m-1}} &= \left( \frac{a_{N_m}}{\sqrt{ \log \log N_m}} \right)^2 \frac{ \log \log N_m}{\log m} \frac{N_m}{N_m - N_{m-1}}  \\
    &= \left( \frac{a_{N_m}}{\sqrt{ \log \log N_m}} \right)^2  \frac{ \log m +  \log \log m}{\log m} \frac{1}{1 - \frac{1}{m-1} \left(1 + \frac{1}{m} \right)^m} ,
\end{align*}
from which it follows that
\begin{align*}
    \lim_{m \to \infty} \frac{r_m^2}{ \log m} = 0 , 
\end{align*}
which implies that for large enough $m$, we have
\begin{align*}
    r_m^2 \leq \frac{\log m}{I(\phi) (1 + \delta)} .
\end{align*}
Applying this, for large enough $m$, we know that
\begin{align*}
    \mathbb{P} \left( W_{[0,1]} \in \frac{1}{b_m} B_{\infty} \left(\phi,\frac{\varepsilon}{2} \right) \right)
\geq \frac{1}{m} .
\end{align*}
If one were to now sum over all terms of this type for $m$, we see that the tail is comparable from below to the harmonic series which diverges. This explains why the proof works. 

Let us now give the necessary details about the path surgery, i.e. the decomposition of the paths into two parts, such that rescaled Brownian motions corresponding to the second parts become independent. 
We first introduce the decomposition for the subsequential limiting function in spe. 
Note that 
$$\delta_m:=\frac{N_{m-1}}{N_m}\to 0, \ m \to \infty$$

We focus on the 
difference 
from the rescaled path at level $m$ to the subsequential limit $\phi$, writing 
\begin{align*}
&\left| \left| \frac{W(N_m t)}{a_{N_m}\sqrt{N_m}}-\phi(t) \right| \right| \\
&= \left| \left| \frac{W(N_m t)}{a_{N_m}\sqrt{N_m}}-\phi(t) \right| \right| \mathbbm{1} \left( t \in [0, \delta_m)\right) + 
\left| \left| \frac{W(N_m t)}{a_{N_m}\sqrt{N_m}}-\phi(t) \right| \right| \mathbbm{1}(t \in [\delta_m, 1]) .
\end{align*}
Taking sup over $t\in [0,\delta_{m}]$ of the first part, gives the upper bound 
\begin{align*}
& \sup_{t \in [0,1]} \left( \left| \left| \frac{W(N_m t)}{a_{N_m}\sqrt{N_m}}-\phi(t) \right| \right| \mathbbm{1} \left( t \in [0, \delta_m)\right) \right) \\
&\leq \frac{1}{a_{N_m}\sqrt{N_m}}\sup_{t \in [0,\delta_m]}\left| \left| W(N_m t) \right| \right| 
+\sup_{t \in [0,\delta_m]}||\phi(t)|| 
\end{align*}
For the first part the Strassen LIL in classical scaling says the limit points w.r.t. supnorm on the interval from zero to one
of the rescaled paths $W(Nt)/\sqrt{ 2N\log\log N}$
 are almost surely equal to the paths the absolutely 
 continuous functions 
 for which $\int_0^1 \Vert \dot\phi(t)\Vert^2 dt \leq 1$.
From this follows with the continuous path function $F(\phi)=\sup_{t\in [0,1]}\Vert \phi(t)\Vert$ that 
\begin{align*}
\sup_{t \in [0,\delta_m]} ||W(N_m t)|| =
\sup_{t \in [0,1]} ||W(N_{m-1} t)|| \leq K \sqrt{2 N_{m-1}\log\log N_{m-1}}
\end{align*}
for all but finitely many $m$ an upper bound, with arbitrary fixed $K>1$. 

This gives, for all but finitely many $m$ an upper bound on the first summand of the form
\begin{align*}
\frac{\sqrt{N_{m-1}}}{a_{N_m}\sqrt{N_m}}K \sqrt{2 \log\log N_{m-1}}
\end{align*}
which goes to zero for our choices of $N_m$. Next, by continuity of the function $\phi$ in $t=0$, we have that the second summand goes to zero since $\delta_m \to 0$ as $ m \to \infty$.

It remains to understand, that for infinitely many $m$, with probability one, we have that  
\begin{align*}
\sup_{t \in [0,1]} \left( \left|  \left| \frac{W(N_m t)}{a_{N_m}\sqrt{N_m}} - \phi(t) \right| \right| \mathbbm{1}(t \in [\delta_m,1])\right)\leq \varepsilon .
\end{align*}
This is a matter of the independent part of the Borel-Cantelli lemma. To prepare, we need Brownian motion paths starting from zero at starting time $t=\delta_m$, and so 
let us write 
\begin{align*}
&\sup_{t \in [0,1]} \left( \left|  \left| \frac{W(N_m t)}{a_{N_m}\sqrt{N_m}} - \phi(t) \right| \right| \mathbbm{1}(t \in [\delta_m,1])\right) \\
&\leq 
\sup_{t \in [0,1]} \left( \left|  \left| \frac{W(N_m t) - W(N_{m-1})}{a_{N_m}\sqrt{N_m}} - (\phi(t) - \phi(\delta_m)) \right| \right| \mathbbm{1}(t \in [\delta_m,1])\right) \\
&+ \left| \left| \frac{W(N_{m-1})}{a_{N_m}\sqrt{N_m}} \right| \right|
+||\phi(\delta_m))|| .
\end{align*}
The terms in the last line go to zero, by arguments we know already: Indeed,  the first term in the last line goes to zero, by the standard LIL for fixed time points, the second term by the continuity of $\phi$ in $t=0$. Using the time reparametrization $t(s) := \delta_m + (1 - \delta_m)s $ and the same $b_m$ as before, we have
\begin{align*}
    &\sup_{t \in [0,1]} \left( \left|  \left| \frac{W(N_m t) - W(N_{m-1})}{a_{N_m}\sqrt{N_m}} - (\phi(t) - \phi(\delta_m)) \right| \right| \mathbbm{1}(t \in [\delta_m,1])\right) \\
    &= \sup_{s \in [0,1]}  \left|  \left|  b_m\frac{W(N_m (\delta_m + (1 - \delta_m)s)) - W(N_{m-1})}{\sqrt{N_m - N_{m-1}}} - (\phi(\delta_m + (1 - \delta_m)s) - \phi(\delta_m)) \right| \right| \\
    &\leq \sup_{s \in [0,1]}  \left|  \left|  b_m\frac{W(N_m (\delta_m + (1 - \delta_m)s)) - W(N_{m-1})}{\sqrt{N_m - N_{m-1}}} - \phi(s) \right| \right| +  \sup_{s \in [0,1]} || \phi(s) - (\phi(\delta_m + (1 - \delta_m)s) - \phi(\delta_m)) || . 
\end{align*}
The last term vanishes as $m \to \infty$ by uniform continuity of $\phi$. One can now observe that the mappings
\begin{align*}
    s \mapsto \frac{W(N_m (\delta_m + (1 - \delta_m)s)) - W(N_{m-1})}{\sqrt{N_m - N_{m-1}}}
\end{align*}
define a countable family indxed by $m$ of independent standard Brownian motions on $[0,1]$, for which we denote by $G(s)$ the prototypical standard Brownian motion on $[0,1]$, and it follows that
\begin{align*}
    &\mathbb{P} \left( \sup_{s \in [0,1]}  \left|  \left|  b_m\frac{W(N_m (\delta_m + (1 - \delta_m)s)) - W(N_{m-1})}{\sqrt{N_m - N_{m-1}}} - \phi(s) \right| \right|  \leq \varepsilon\right) \\
    &= \mathbb{P} \left( \sup_{s \in [0,1]}  \left|  \left|  b_mG(s) - \phi(s) \right| \right|  \leq \varepsilon \right) \\
    &= \mathbb{P} \left( b_m G \in B_\infty (\phi, \varepsilon)\right) .
\end{align*}
Now, by the earlier calculation, it follows that for large enough $m \geq M$
\begin{align*}
    &\sum_{m=M}^\infty \mathbb{P} \left( \sup_{s \in [0,1]}  \left|  \left|  b_m\frac{W(N_m (\delta_m + (1 - \delta_m)s)) - W(N_{m-1})}{\sqrt{N_m - N_{m-1}}} - \phi(s) \right| \right|   \leq \varepsilon\right) \\
    &= \sum_{m=M}^\infty \mathbb{P} \left( b_m G \in B_\infty (\phi, \varepsilon)\right) \geq \sum_{m=M}^\infty \frac{1}{m} = \infty .
\end{align*}
Since this hold for any $\varepsilon > 0$, by a standard Borel-Cantelli argument, it follows that
\begin{align*}
    \mathbb{P} \left( \frac{W_N (\cdot)}{a_N \sqrt{N}} \in B_\infty (\phi, \varepsilon) \text{ i.o.}\right) = 1 .
\end{align*}
In particular, by construction, there is countable set of polynomials satisfying $ p(0) = 0$ that are dense in $C_0 ([0,1])$, and each polynomial $p$ naturally  satisfies $\int_0^1 dt \ || \dot{p}||^2 < \infty$. Let us call the countable set of polynomials $P$. It follows that 
\begin{align*}
    \mathbb{P} \left( \bigcap_{p \in P, \ q \in \mathbb{Q}_+} \left\{\frac{W_N (\cdot)}{a_N \sqrt{N}} \in B_\infty (p, q) \text{ i.o.}\right\} \right) = 1 ,
\end{align*}
which shows that
\begin{align*}
    P \subset \mathcal{CP} \left( \frac{W_N (\cdot)}{a_N \sqrt{N}} \right) \text{ a.s.,}
\end{align*}
from which the result follows by taking closures.
\end{proof}
\noindent
The result concerning the limit points of the sub-loglog scaled functional random walk is possibly folklore, and we were unable to find a suitable reference for this fact.
\subsubsection{Standard random walks}
As stated, the same results for standard random walks follow now as corollaries of the results for functional random walks.
\begin{lemma} \label{thm:standardLimits}
We have the following.
\begin{enumerate}
    \item If
    \begin{align*}
    \lim_{n \to \infty} \frac{a_n}{\sqrt{2 \log \log n}} =\infty ,
    \end{align*}
    then it follows that
\begin{align*}
 \left(  \frac{S_n[h]}{a_n\sqrt{n}} \right) \text{ is relatively compact a.s.}, 
\end{align*}
and
    \begin{align*}
    \mathcal{C} \mathcal{P}\left(  \frac{S_n [h]}{a_n \sqrt{n}}  \right)  = \left\{0 \right\} \text{ a.s.}  \end{align*}

\item If 
\begin{align*}
\lim_{n \to \infty} \frac{a_n}{\sqrt{2 \log \log n}} = 1 ,   
\end{align*}
then it follows that
\begin{align*}
 \left(  \frac{S_n[h]}{a_n\sqrt{n}} \right) \text{ is relatively compact a.s.}, 
\end{align*}
and
\begin{align*}
\mathcal{C} \mathcal{P}\left(  \frac{S_n [h]}{a_n \sqrt{n}}  \right)  = \left\{  z \in \mathbb{R}^d : \left< z, \Sigma^{-1} z \right> \leq 1 \right\} \text{ a.s.}     
\end{align*}

\item If $\mathbb{E} || h (i)||^2 (\log_+ || h(i)||)^2 < \infty$ and
\begin{align*}
\lim_{n \to \infty} \frac{a_n}{\sqrt{2 \log \log n}} = 0 , 
\end{align*}
then it follows that
\begin{align*}
\mathcal{C} \mathcal{P}\left(  \frac{S_n [h]}{a_n \sqrt{n}}  \right)  = \mathbb{R}^d \text{ a.s.}    
\end{align*}
\end{enumerate}
\end{lemma}
\begin{proof}
The first and second claim by using the continuous mapping $T : C_0 ([0,1]) \to \mathbb{R}^d$  given by the pointwise evaluation
\begin{align*}
    T (\phi) = \phi(1) .
\end{align*}
The relative compactness part follows since continuous maps preserve compactness. Since the set of limit points is compact for these two cases, it follows that
\begin{align*}
    \mathcal{CP} \left( \frac{S_n [h]}{a_n \sqrt{n}} \right) = \mathcal{CP} \left( T \left( \frac{S_n[h](\cdot)}{a_n \sqrt{n}}  \right) \right) = T \left( \mathcal{CP} \left( \frac{S_n[h] (\cdot)}{a_n \sqrt{n}}\right)\right)  \text{ a.s.} 
\end{align*}
In the first case, we immediately have
\begin{align*}
    T \left( \mathcal{CP} \left( \frac{S_n[h] (\cdot)}{a_n \sqrt{n}}\right)\right) = T (\{ 0 \}) = \{0 \} \text{ a.s.}
\end{align*}
For the second case, we have
\begin{align*}
     T \left( \mathcal{CP} \left( \frac{S_n[h] (\cdot)}{a_n \sqrt{n}}\right)\right) = \left\{ \phi(1) : \int_0^1 dt \ \left< \dot{\phi} (t), \Sigma^{-1} \dot{\phi} (t)\right> \leq 1 \right\}
\end{align*}
Selecting $\phi(t) := t z$, with $z \in \mathbb{R}^d$ satisfying $\left< z, \Sigma^{-1} z \right> \leq 1$ shows that
\begin{align*}
    \{ z \in \mathbb{R}^d : \left< z, \Sigma^{-1} z \right> \leq 1 \}\subset \left\{ \phi(1) : \int_0^1 dt \ \left< \dot{\phi} (t), \Sigma^{-1} \dot{\phi} (t)\right> \leq 1 \right\} .
\end{align*}
For the other side, observe that
\begin{align*}
    \left< \phi(1), \Sigma^{-1} \phi(1) \right> = \int_0^1 dt \int_0^1 ds \ \left<  \Sigma^{-\frac{1}{2}} \dot{\phi}(t),  \Sigma^{-\frac{1}{2}} \dot{\phi}(s) \right> \leq \left( \int_0^1 dt \ ||   \Sigma^{-\frac{1}{2}} \dot{\phi}(t) || \right)^2  \leq 1 ,
\end{align*}
which shows that
\begin{align*}
    \left\{ \phi(1) : \int_0^1 dt \ \left< \dot{\phi} (t), \Sigma^{-1} \dot{\phi} (t)\right> \leq 1 \right\}  \subset \{ z \in \mathbb{R}^d : \left< z, \Sigma^{-1} z \right> \leq 1 \} .
\end{align*}
The third claim follows by same argument as the previous claim by using the map $\phi(t) := tz$ for $z \in \mathbb{R}^d$.
\end{proof}
\noindent
\subsection{Topological properties of asymptotic states}
\noindent
In the previous two subsections, we first showed that the various states and metastates reduce asymptotically to investigations of objects depending explicitly on either random walks or functional random walks, as characterized by the results \cref{thm:FVGSasymptotic}, \cref{thm:overlapAsymptotics}, and \cref{thm:empiricalAsymptotic}. In the subsection before this one, we also proved a variety of results concerning limit points and general limit theorems of random walks and functional random walks. We now clarify the explicit topological dependence of the asymptotic states and metastates on the random walks. 

If the dependence of the asymptotic states is parametrically continuous with respect to the explicit dependence on the corresponding random walk or functional random walk, then it is particularly easy to investigate the limit points of this continuous mapping. The following three results concern the topological regularity and characterization of the image of the finite-volume Gibbs state, the overlap distribution, and the empirical metastate.

The first one concerns the asymptotic state of the FVGS.
\begin{lemma} \label{thm:FVGSasymptoticRegularity}
    The mapping $\mathbb{R}^d \ni z \mapsto \overline{\nu}_z \in \mathcal{M}_1 ((\mathbb{R}^d)^\mathbb{N})$ is bounded Lipschitz, and 
    \begin{align*}
        \overline{\operatorname{Image} ( z   \mapsto \overline{\nu}_z)} = \operatorname{ex} \mathcal{G} \cup \mathcal{G}^{\operatorname{tilt}} .
    \end{align*}
\end{lemma}
\begin{proof}
    We will first prove the claim concerning the closure of the image. It is clear that
    \begin{align*}
        \operatorname{Image} ( z   \mapsto \overline{\nu}_z) = \mathcal{G}^{\operatorname{tilt}}
    \end{align*}
    and thus it is enough to show that
    \begin{align*}
        \operatorname{ex} \mathcal{G} \subset \overline{\mathcal{G}^{\operatorname{tilt}}}
    \end{align*}
    If we consider an element $\nu_\Omega \in \operatorname{ex} \mathcal{G}$, where $\Omega \in \mathbb{S}^{d-1}$,   then the sequence $\{ \overline{\nu}_{n \Omega}\}_{n=1}^\infty$ contained in $\mathcal{G}^{\text{tilt}}$ satisfies
    \begin{align*}
         \lim_{n \to \infty} d (\overline{\nu}_{n \Omega}, \nu_\Omega) = 0
    \end{align*}
    by the Laplace principle. Note that this can also be restated by saying that
    \begin{align} \label{eq:tauLaplace}
        \lim_{n \to \infty} d (\tau_{n \Omega}, \delta_{\Omega}) = 0 ,    
    \end{align}
    and the mapping $\Omega \mapsto \nu_\Omega$ is continuous. This shows that 
    \begin{align*}
        \nu_\Omega \in \overline{\mathcal{G}^{\operatorname{tilt}}}
    \end{align*}
    and thus
    \begin{align*}
       \operatorname{ex} \mathcal{G} \subset \overline{\mathcal{G}^{\operatorname{tilt}}}
    \end{align*}
    as desired.
    
    Now, we will prove the claim that the mapping $z \mapsto \overline{\nu}_z$ is bounded Lipschitz. To that end, we have
\begin{align*}
d (\overline{\nu}_{z_1}, \overline{\nu}_{z_2}) \leq || \tau_{z_1} - \tau_{z_2}||_{\operatorname{TV}} = \int_{\mathbb{S}^{d - 1}} d \Omega \ \left| \frac{d \tau_{z_1} (\Omega)}{d \Omega} - \frac{d \tau_{z_2} (\Omega)}{d \Omega} \right|     ,
\end{align*}
where $|| \cdot ||_{\operatorname{TV}}$ is the total variation norm, and 
\begin{align*}
\frac{d \tau_{z} (\Omega)}{d \Omega}  := \left( \int_{\mathbb{S}^{d - 1}} d \Omega \ e^{ \sqrt{\beta(\beta -d)} \left< z, \Omega \right>} \right)^{-1}   e^{ \sqrt{\beta(\beta -d)} \left< z, \Omega \right>} .
\end{align*}
Denote the partition function in the above expression by
\begin{align*}
Q(z) :=  \int_{\mathbb{S}^{d - 1}} d \Omega \ e^{ \sqrt{\beta(\beta -d)} \left< z, \Omega \right>}  .
\end{align*}
By Pinsker's inequality, it follows that 
\begin{align} \label{eq:tauTotalVariation}
|| \tau_{z_1} - \tau_{z_2}||_{\operatorname{TV}} \leq \sqrt{2 \operatorname{D}_{\operatorname{KL}} (\tau_{z_2} || \tau_{z_1})} ,   
\end{align}
where $ \operatorname{D}_{\operatorname{KL}} (\tau_{z_2} || \tau_{z_1})$ is the relative entropy given by
\begin{align*}
     \operatorname{D}_{\operatorname{KL}} (\tau_{z_2} || \tau_{z_1}) = \int \tau_{z_2} (d \Omega) \ln \frac{\frac{d \tau_{z_2} (\Omega)}{d \Omega}}{\frac{d \tau_{z_1} (\Omega)}{d \Omega}} .
\end{align*}
and we can directly compute that
\begin{align*}
\operatorname{D}_{\operatorname{KL}} (\tau_{z_2} || \tau_{z_1}) = \ln Q(z_1) - \ln Q(z_2) + \sqrt{\beta(\beta - d)}\left< z_2 - z_1, \tau_{z_2} (\Omega) \right>     .
\end{align*}
We compute
\begin{align*}
\ln Q(z_1)  = \ln Q (z_2) + \sqrt{\beta(\beta -d)}\left< z_1 - z_2, \tau_{z_2} (\Omega) \right> + (\beta(\beta -d))\int_0^1 dt \ (1 - t) \left<z_1 - z_2, \operatorname{Var}_{\tau_{z_2 + t (z_1 - z_2)}} (\Omega) (z_1 - z_2) \right> ,
\end{align*}
and we note the trivial upper bound
\begin{align*}
\left<z_1 - z_2, \operatorname{Var}_{\tau_{z_1 + t (z_2 - z_1)}} (\Omega) (z_1 - z_2) \right> \leq || z_1 - z_2||^2 .   
\end{align*}
It follows that 
\begin{align} \label{eq:tauRelativeEntropy}
\operatorname{D}_{\operatorname{KL}} (\tau_{z_2} || \tau_{z_1}) \leq (\beta(\beta -d)) || z_2 - z_1||^2 
\end{align}
and thus
\begin{align} \label{eq:finiteVolumeLipschitz}
d (\overline{\nu}_{z_1}, \overline{\nu}_{z_2}) \leq \sqrt{2 (\beta(\beta -d))} || z_2 - z_1 || .    
\end{align}
\end{proof}
\noindent
The second concerns the asymptotic overlap distribution.
\begin{lemma} \label{thm:overlapRegularity}
    The mapping $[0, \infty) \ni R \mapsto \rho_R \in \mathcal{M}_1 (\mathbb{R})$ is bounded Lipschitz, and 
    \begin{align*}
        \overline{\operatorname{Image} (R \mapsto \rho_R)} = \{\rho_R : R \geq 0\} \cup \left\{ \delta_{1 - \frac{d}{\beta}} \right\} .
    \end{align*}
\end{lemma}
\begin{proof}
   By the same argument as for \cref{thm:FVGSasymptoticRegularity}, it is enough to show that
   \begin{align*}
       \left\{\delta_{1 - \frac{d}{ \beta}} \right\} \subset \overline{\operatorname{Image} (R \mapsto \rho_R)}
   \end{align*}
   to conclude that
   \begin{align*}
       \overline{\operatorname{Image} (R \mapsto \rho_R)} = \{\rho_R : R \geq 0\} \cup \left\{ \delta_{1 - \frac{d}{\beta}} \right\} .
   \end{align*}
   To that end, we can rewrite $\rho_R$ as follows
   \begin{align*}
       \rho_R = \int_{\mathbb{S}^{d-1}} \tau_{R e_1} (d \Omega) \int_{\mathbb{S}^{d-1}} \tau_{R e_1} (d \Omega') \delta_{(1 - \frac{d}{\beta}) \left< \Omega, \Omega' \right>} .
   \end{align*}
   Again, from the previous proof, we know by \cref{eq:tauLaplace} that
   \begin{align*}
       \lim_{R \to \infty} d (\tau_{R e_1}, \delta_{e_1}) = 0 .
   \end{align*}
   Applied to $\rho_R$, it follows that $\rho_R \to \delta_{(1 - \frac{d}{\beta}) \left< e_1, e_1 \right>} = \delta_{(1 - \frac{d}{\beta})}$ in the limit as $R \to \infty$ as desired.
   
   For the bounded Lipschitz claim, by \cref{eq:tauTotalVariation} and \cref{eq:tauRelativeEntropy}, we have
   \begin{align*}
       d(\rho_R, \rho_R') \leq 2 d (\tau_{R e_1}, \tau_{R' e_1}) \leq 2 \sqrt{2 \beta (\beta - d)} |R - R'|
   \end{align*}
   as desired. 
\end{proof}
\noindent
The third and final one concerns the asymptotic empirical distribution.
\begin{lemma} \label{thm:empiricalRegularity}
    The mapping $C_0 ([0,1]) \ni \phi \mapsto \int_0^1 dt \  \delta_{\overline{\nu}_{\frac{\phi(t)}{\sqrt{t}}}} \in \mathcal{M}_1 \left(\mathcal{M}_1 ((\mathbb{R}^d)^\mathbb{N}) \right)$ is bounded Lipschitz, and 
    \begin{align*}
        \overline{\operatorname{Image} \left(\phi \mapsto \int_0^1 dt \  \delta_{\overline{\nu}_{\frac{\phi(t)}{\sqrt{t}}}} \right)} = \mathcal{M}_1 (\mathcal{\operatorname{ex} \mathcal{G} \cup \mathcal{G}^{\operatorname{tilt}}}).
    \end{align*}
\end{lemma}
\begin{proof}
    The inclusion
    \begin{align*}
        \operatorname{Image} \left(\phi \mapsto \int_0^1 dt \  \delta_{\overline{\nu}_{\frac{\phi(t)}{\sqrt{t}}}} \right) \subset \mathcal{M}_1 (\mathcal{\mathcal{G}^{\operatorname{tilt}}})
    \end{align*}
    is immediate. We then use the fact that
    \begin{align*}
        \overline{\mathcal{M}_1 (\mathcal{G}^{\operatorname{tilt}})} = \mathcal{M}_1 \left( \overline{\mathcal{G}^{\text{tilt}}} \right) = \mathcal{M}_1 (\mathcal{\operatorname{ex} \mathcal{G} \cup \mathcal{G}^{\operatorname{tilt}}}) ,
    \end{align*}
    from which we obtain
    \begin{align*}
        \overline{\operatorname{Image} \left(\phi \mapsto \int_0^1 dt \  \delta_{\overline{\nu}_{\frac{\phi(t)}{\sqrt{t}}}} \right)} \subset \overline{\mathcal{M}_1 (\mathcal{G}^{\operatorname{tilt}})} = \mathcal{M}_1 (\mathcal{\operatorname{ex} \mathcal{G} \cup \mathcal{G}^{\operatorname{tilt}}}) ,
    \end{align*}
    as desired. For the opposite inclusion, let $Q \subset \mathcal{M}_1 (\mathcal{G}^\text{tilt} )$ be given by
    \begin{align*}
        Q:= \left\{\sum_{i=1}^k p_i \delta_{\overline{\nu}_{z_i}} : k \text{ finite}, \ p_i \geq 0, \ \sum_{i=1}^k p_i = 1, \ z_i \in \mathbb{R}^d \right\} .
    \end{align*}
    We have
    \begin{align*}
        \overline{Q} = \overline{\mathcal{M}_1 (\mathcal{G}^\text{tilt} )} = \mathcal{M}_1 (\mathcal{\operatorname{ex} \mathcal{G} \cup \mathcal{G}^{\operatorname{tilt}}}) .
    \end{align*}
    It is then sufficient to show that 
    \begin{align*}
        Q \subset \overline{\operatorname{Image} \left(\phi \mapsto \int_0^1 dt \  \delta_{\overline{\nu}_{\frac{\phi(t)}{\sqrt{t}}}} \right)  }
    \end{align*}
    to prove the desired inclusion. To this end, let $q \in Q$ be an arbitrary element with associated finite sequences $p_i$ and $z_i$ from the definition of $Q$. Consider the discontinuous function $\phi_1 : [0,1] \to \mathbb{R}^d$ given by
    \begin{align*}
        \phi_1 (t) := \sqrt{t} \sum_{i=1}^k z_i \mathbbm{1} \left( t \in \left( \sum_{j=1}^{i-1} p_j, \sum_{j=1}^{i} p_j  \right] \right) .
    \end{align*}
    For such a function, it follows that
    \begin{align*}
        \int_0^1 dt \ \delta_{\overline{\nu}_{\frac{\phi_1 (t)}{\sqrt{t}}}} = \sum_{i=1}^k p_i \delta_{\overline{\nu}_{z_i}} = q .
    \end{align*}
    Denote by $g : [0,1] \to \mathbb{R}^d$ the discontinuous part of $\phi_1$ given by
    \begin{align*}
        g(t) := \sum_{i=1}^k z_i \mathbbm{1} \left( t \in \left( \sum_{j=1}^{i-1} p_j, \sum_{j=1}^{i} p_j  \right] \right) .
    \end{align*}
    We use a standard family of continuous mollifiers $f_\varepsilon$ such that $f_\varepsilon * g \in C ([0,1])$ and 
    \begin{align*}
        \lim_{\varepsilon \to 0^+} || g - f_\varepsilon * g||_{L^1 ([0,1])} = 0 .
    \end{align*}
    It follows that
    \begin{align*}
        d \left( \int_0^1 dt \ \delta_{\overline{\nu}_{\frac{\phi_1 (t)}{\sqrt{t}}}}, \int_0^1 dt \ \delta_{\overline{\nu}_{\frac{\sqrt{t} (f_\varepsilon * g) (t)}{\sqrt{t}}}} \right) \leq \sqrt{2 \beta(\beta - d)}\int_0^1 dt \ |g(t) - (f_\varepsilon * g)(t)| =  \sqrt{2 \beta(\beta - d)} || g - f_\varepsilon * g||_{L^1 ([0,1])} .
    \end{align*}
    Identifying $q$, we have
    \begin{align*}
        \lim_{\varepsilon \to 0^+}d \left( q, \int_0^1 dt \ \delta_{\overline{\nu}_{\frac{\sqrt{t} (f_\varepsilon * g) (t)}{\sqrt{t}}}} \right) = 0 ,
    \end{align*}
    which shows that
    \begin{align*}
        Q \subset \overline{\operatorname{Image} \left(\phi \mapsto \int_0^1 dt \  \delta_{\overline{\nu}_{\frac{\phi(t)}{\sqrt{t}}}} \right)  }
    \end{align*}
    since $\sqrt{\cdot} (f_\varepsilon * g) (\cdot)  \in C_0 ([0,1])$, and the full equality of the sets follows.
    
    For the bounded Lipschitz claim, by \cref{eq:finiteVolumeLipschitz}, we have
    \begin{align*}
         d \left( \int_0^1 dt \ \delta_{\overline{\nu}_{\frac{\phi(t)}{\sqrt{t}}}},\int_0^1 dt \ \delta_{\overline{\nu}_{\frac{\phi'(t)}{\sqrt{t}}}}\right) &\leq \int_0^1 dt \ d \left( \overline{\nu}_{\frac{\phi(t)}{\sqrt{t}}}, \overline{\nu}_{\frac{\phi'(t)}{\sqrt{t}}}\right) \leq \left( \sqrt{2 \beta (\beta - d)} \int_0^1 \frac{dt}{\sqrt{t}} \right) \sup_{t \in [0,1]} || \phi (t) - \phi'(t)|| .
    \end{align*}
\end{proof}
\noindent
In contrast with the previous result, the following result shows that the corresponding compact case cannot realize as large and rich of a collection of metastates.
\begin{lemma} \label{thm:loglogNoInclusion}
    We have
    \begin{align*}
        \mathcal{M}_1 (\mathcal{G}^{\operatorname{tilt}} (\Sigma^{\frac{1}{2}} B_d (0,1))) \not \subset \left\{ \int_0^1 dt \ \delta_{\overline{\nu}_{\frac{f(t)}{\sqrt{t}}}} : f \in C_0 ([0,1]), \  \text{f is absolutely continuous}, \ \int_0^1 dt \ \left<f' (t), \Sigma^{-1} f' (t) \right> \leq 1\right\} .
    \end{align*}
\end{lemma}
\begin{proof}
    For this proof, it is sufficient to find a single element of the left hand side which cannot be realized as an object of the right hand side. To that end, we claim that any
    \begin{align*}
        \delta_{\overline{\nu}_{z}}
    \end{align*}
    with $z \not = 0$ such that $\left< z, \Sigma^{-1} z \right> \leq 1$ is such an element. Towards a contradiction, suppose instead that there exists some $f$ such that
    \begin{align*}
        \delta_{\overline{\nu}_{z}} = \int_0^1 dt \ \delta_{\overline{\nu}_{\frac{f(t)}{\sqrt{t}}}} \iff \ \forall g \in M_b (\mathcal{M}_1 ((\mathbb{R}^d)^\mathbb{N})), \  g(\overline{\nu}_z) = \int_0^1 dt \ g \left( \overline{\nu}_{\frac{f(t)}{\sqrt{t}}}\right) ,
    \end{align*}
    where $M_b (\cdot)$ is the space of measurable bounded functions. Now selecting $g (\mu) = \mathbbm{1}(\mu \not = \overline{\nu}_z)$ it follows that
    \begin{align*}
        \int_0^1 dt \ \mathbbm{1}\left( \overline{\nu}_{\frac{f(t)}{\sqrt{t}}} \not = \overline{\nu}_z\right) = 0 ,
    \end{align*}
    which in turn implies that $\overline{\nu}_{\frac{f(t)}{\sqrt{t}}} = \overline{\nu}_z$ Lebesgue a.e $t \in (0,1]$. Since the mapping $t \mapsto \overline{\nu}_{\frac{f(t)}{\sqrt{t}}}$ is continuous, it follows that we can elevate the previous statement to holding for all $t \in (0,1]$. Now, with the equality of measure for all $t \in (0,1]$, we specialize to a particular observable, and we compute
    \begin{align*}
        \overline{\nu}_z (\phi (1)) = \sqrt{1 - \frac{d}{ \beta}} \int_{\mathbb{S}^{d-1}} \tau_z (d \Omega) \ \Omega = \frac{\sqrt{1 - \frac{d}{ \beta}}}{\sqrt{\beta (\beta - d)}} \frac{d}{dz} \ln \int_{\mathbb{S}^{d-1}} d \Omega \ e^{ \sqrt{\beta (\beta - d)} \left< z, \Omega \right>} .
    \end{align*}
    For two different values $z,z'$, we can compare the two values as follows
    \begin{align*}
        \left< z - z', \overline{\nu}_z (\phi(1)) - \overline{\nu}_{z'} (\phi(1)) \right> = (\beta - d) \left< z - z',  \operatorname{Var}_{z^*} (\Omega) (z - z') \right> ,
    \end{align*}
    where $z^*$ is a point contained in the line segment between $z$ and $z'$, and the variance now refers to the variance with respect to the probability measure with density
    \begin{align*}
        \frac{d \Omega \ e^{ \sqrt{\beta (\beta - d)} \left< z^*, \Omega \right>}}{\int_{\mathbb{S}^{d-1}} d \Omega \ e^{ \sqrt{\beta (\beta - d)} \left< z^*, \Omega \right>} } .
    \end{align*}
    For convenience, we denote the set $\{z \in \mathbb{R}^d : \left< z, \Sigma^{-1} z \right> \leq 1\}$ as $B_d^{\Sigma^{\frac{1}{2}}} (0,1)$, and we note that the set $B_d^{\Sigma^{\frac{1}{2}}} (0,1)$ is convex. It follows that the point $z^*$ is in $ B_d^{\Sigma^{\frac{1}{2}}}(0,1)$ since it is in the line segment between two points inside the given set. Since the probability measure defined by the density above is non-degenerate for all values of $z^* \in \mathbb{R}^d$, it follows that
    \begin{align*}
        \operatorname{Var}_{z^*} (\Omega) > 0
    \end{align*}
    in the sense of matrices. The mapping $ B_d^{\Sigma^{\frac{1}{2}}} (0,1) \ni z^* \mapsto  \operatorname{Var}_{z^*} (\Omega)$ is continuous, and as a result, there exists $C > 0$ such that
    \begin{align*}
         \operatorname{Var}_{z^*} (\Omega) \geq C ,
    \end{align*}
    where we understand $C$ to be multiplied by the identity matrix. It follows that
    \begin{align*}
        \left< z - z', \overline{\nu}_z (\phi(1)) - \overline{\nu}_{z'} (\phi(1)) \right> \geq C (\beta - d) || z - z'||^2 .
    \end{align*}
    For the final step, note that
    \begin{align*}
         \left| \left| \frac{\Sigma^{-\frac{1}{2}} f(t)}{\sqrt{t}} \right| \right| \leq 1 ,
    \end{align*}
    and thus
    \begin{align*}
        \left< z - \frac{f(t)}{\sqrt{t}}, \overline{\nu}_z (\phi(1)) - \overline{\nu}_{\frac{f(t)}{\sqrt{t}}} (\phi(1)) \right> \geq C (\beta - d) \left| \left| z - \frac{f(t)}{\sqrt{t}} \right| \right|^2 .
    \end{align*}
    Now, since $\overline{\nu}_z = \overline{\nu}_{\frac{f(t)}{\sqrt{t}}}$ for all $t \in (0,1]$, then it follows that
    \begin{align*}
        \frac{f(t)}{\sqrt{t}} = z, \ t \in (0,1] .
    \end{align*}
    This is a contradiction since now $f(t) = z \sqrt{t}$, and it follows that
    \begin{align*}
        \int_0^1 dt \left< f'(t), \Sigma^{-1} f'(t) \right> = \frac{\left< z, \Sigma^{-1} z \right>}{4}\int_0^1 \frac{dt}{t} = \infty .
    \end{align*}
    We can conclude that indeed $\delta_{\overline{\nu}_z}$ for $z \not = 0$ cannot belong to the desired set which proves the claim.
\end{proof}
\noindent
The following results the characterization of barycenters of NS-metastates.
\begin{lemma} \label{thm:barycenters}
    We have
    \begin{align*}
        \left\{ \int_{\mathcal{M}_1 ((\mathbb{R}^d)^{\mathbb{N}})} \mathcal{K} (d \mu) \ \mu :  \mathcal{K} \in \mathcal{M}_1 (\overline{\mathcal{G}^{\operatorname{tilt}}})\right\} = \mathcal{G} . 
    \end{align*}
\end{lemma}
\begin{proof}
    Denote the barycenter map $B : \mathcal{M}_1 \left(\mathcal{M}_1 ((\mathbb{R}^d)^{\mathbb{N}}) \right) \to \mathcal{M}_1 ((\mathbb{R}^d)^{\mathbb{N}})$ given by
    \begin{align*}
        B (\mathcal{K}) := \int_{\mathcal{M}_1 ((\mathbb{R}^d)^{\mathbb{N}})} \mathcal{K} (d \mu) \ \mu .
    \end{align*}
    We have
    \begin{align*}
        d (B(\mathcal{K}), B(\mathcal{K}')) \leq d(\mathcal{K}, \mathcal{K}') ,
    \end{align*}
    so we see that the barycenter map is bounded Lipschitz and thus continuous. Since $\mathcal{M}_1 (\overline{\mathcal{G}^{\operatorname{tilt}}})$ is compact and convex, it follows that $B (\mathcal{M}_1 (\overline{\mathcal{G}^{\operatorname{tilt}}}))$ is compact and convex. It remains to show that $\operatorname{ex} \mathcal{G} \subset B (\mathcal{M}_1 (\overline{\mathcal{G}^{\operatorname{tilt}}}))$, but this is immediate since $\delta_{\nu_{\Omega}} \in \mathcal{M}_1 (\overline{\mathcal{G}^{\operatorname{tilt}}})$ for any $\Omega \in \mathbb{S}^{d - 1}$. The result follows. 
\end{proof}
\noindent
For completeness, we present the following simple result concerning the interplay between continuity, relative compactness, and limit points.
\begin{lemma} \label{thm:continuityLimitPoints}
    If $\{ x_n \}_{n =1}^\infty$ is a sequence of elements in a Polish space $X$, and $f : X \to Y$ is a continuous function from $X$ to another Polish space $Y$, then it follows that
    \begin{align*}
        f \left( \mathcal{CP} (x_n)\right) \subset \mathcal{CP}  (f(x_n)), \ \overline{f \left( \mathcal{CP} (x_n)\right)} \subset \mathcal{CP}  (f(x_n))  , \ \mathcal{CP} (f(x_n)) \subset \overline{f(X)} .
    \end{align*}
    Furthermore, with additional assumptions we have the following.
    \begin{enumerate}
        \item  If in addition $\{ x_n \}_{n =1}^\infty$ is relatively compact in $X$, then it follows that
    \begin{align*}
        f \left( \mathcal{CP} (x_n)\right) = \mathcal{CP}  (f(x_n))
    \end{align*}
    \item If in addition $\mathcal{CP} (x_n) = X$, then it follows that
    \begin{align*}
        \mathcal{CP} (f(x_n)) = \overline{f(X)} .
    \end{align*}
    \end{enumerate}
    Alternatively, if $\{ x_n \}_{n=1}^\infty$ satisfies either of the two additional assumptions given, then it follows that
    \begin{align*}
        \mathcal{CP} (f(x_n)) = \overline{f \left( \mathcal{CP} (x_n)\right)} .
    \end{align*}
   
\end{lemma}
\begin{proof} For the first statement in the first line of statements, if $x \in \mathcal{CP} (x_n)$, then there exists $(n_k)$ such that $x_{n_k} \to x$ , and since $f$ is continuous, it follows that $f(x_{n_k}) \to f(x)$, which shows that $f(x) \in \mathcal{CP} (f(x_n))$ as desired. The second follows since the set of limit points is always closed, and the third statement is the trivial inclusion.

For the first statement with additional assumptions, it is sufficient to prove that
\begin{align*}
    \mathcal{CP} (f(x_n)) \subset f (\mathcal{CP}(x_n)) .
\end{align*}
To this end, if $\{ x_n \}_{n \in \mathbb{N}}$ is relatively compact, then it follows that $\mathcal{CP} (x_n)$ is compact. Now, if $y \in Y$ is such that $f(x_{n_k}) \to y$ for some $(n_k)$, then by compactness there is a subsubsequence $(n_{k_j})$ such that $x_{n_{k_j}} \to x \in \mathcal{CP} (x_n)$. Using continuity, this implies that $f(x) = y$, which shows that $y \in f (\mathcal{CP} (x_n))$ as desired. The second statement simply follows by taking the closure of the inclusion
\begin{align*}
    \mathcal{CP} (f(x_n)) \subset f(X) .
\end{align*}
\end{proof}
\section{Main theorems} \label{sec:mainResults}
The main results now follow as a synthesis of the results of the previous section, and the following theorems along with their presentations are summarized in \cref{tbl:table1} appearing in the introduction.
\subsection{Finite-volume Gibbs states}
\begin{theorem} \label{thm:FVGSclusterPoints}
We have the following.
\begin{enumerate}
    \item If
    \begin{align*}
    \lim_{n \to \infty} \frac{a_n}{\sqrt{2 \log \log n}} =\infty ,
    \end{align*}
    then it follows that
    \begin{align*}
    \mathcal{C} \mathcal{P}\left(  \mu_n [h]  \right)  = \left\{ \overline{\nu}_0   \right\} \text{ a.s.}  
    \end{align*}

\item If 
\begin{align*}
\lim_{n \to \infty} \frac{a_n}{\sqrt{2 \log \log n}} = 1 ,   
\end{align*}
then it follows that
\begin{align*}
\mathcal{C} \mathcal{P}\left(  \mu_n[h]  \right)  = \left\{ \overline{\nu}_z : z \in \mathbb{R}^d, \ \left< z, \Sigma^{-1} z \right> \leq 1 \right\} \text{ a.s.}     
\end{align*}

\item If $\mathbb{E} || h (i)||^2 (\log_+ || h(i)||)^2 < \infty$ and
\begin{align*}
\lim_{n \to \infty} \frac{a_n}{\sqrt{2 \log \log n}} = 0 , 
\end{align*}
then it follows that
\begin{align*}
\mathcal{C} \mathcal{P}\left(  \mu_n [h]  \right)  = \overline{\left\{ \overline{\nu}_z : z \in \mathbb{R}^d \right\}} = \left\{ \overline{\nu}_z : z \in \mathbb{R}^d \right\} \cup \left\{ \nu_\Omega : z \in \mathbb{S}^{d-1} \right\}\text{ a.s.}    
\end{align*}
\end{enumerate}
\end{theorem}
\begin{proof}
    By \cref{thm:FVGSasymptotic}, it follows that
    \begin{align*}
        \mathcal{CP} (\mu_n[h]) = \mathcal{CP} \left(\overline{\nu}_{\frac{S_n [h]}{a_n \sqrt{n}}} \right) \text{ a.s.}
    \end{align*}
    By \cref{thm:FVGSasymptoticRegularity}, the mapping $z \mapsto \overline{\nu}_z$ is continuous, and by combining \cref{thm:standardLimits} with \cref{thm:continuityLimitPoints}, it follows that
    \begin{align*}
        \mathcal{CP} \left(\overline{\nu}_{\frac{S_n [h]}{a_n \sqrt{n}}} \right) = \overline{\overline{\nu} \left( \mathcal{CP} \left( \frac{S_n [h]}{a_n \sqrt{n}}\right) \right)} ,
    \end{align*}
    where we understand $\overline{\nu} (\cdot)$ as the image of the set is acting on. One can now match each scaling with the corresponding scaling and assumptions in \cref{thm:standardLimits}, and the result follows.
\end{proof}
\begin{theorem} \label{thm:FVGSconvergenceInLaw}
We have
\begin{align*}
\lim_{n \to \infty} (h,\mu_n[h]) = \left(h',\overline{\nu}_{0} \right)   
\end{align*}
in law, where $h'$ is distributed according to $h$. Consequently, the(a) Aizenman-Wehr metastate is given by
\begin{align*}
    \kappa [h] = \delta_{\overline{\nu}_0} .
\end{align*}
\end{theorem}
\begin{proof}
    Using \cref{thm:FVGSasymptotic}, it is enough to prove convergence in law of the following object
\begin{align} \label{eq:placeholderSkorohodFVGS1}
    \overline{\nu}_{\frac{S_n[h]}{a_n \sqrt{n}}}
\end{align}
as $n \to \infty$. By an abuse of notation, using the central limit theorem along with the Skorohod coupling presented in \cref{thm:skorohodCoupling}, it is enough to prove convergence in law of \cref{eq:placeholderSkorohodFVGS1} in the case where
\begin{align*}
    \lim_{n \to \infty} \left( h, \frac{S_n [h]}{\sqrt{n}} \right) = (h',G) \text{ a.s.,}
\end{align*}
where $G$ is a centered Gaussian random variable with covariance $\Sigma$ independent of $h'$. However, since
\begin{align*}
    \lim_{n \to \infty} a_n = \infty,
\end{align*}
it follows that
\begin{align} \label{eq:placeholderSkorohodFVGS2}
    \lim_{n \to \infty} \frac{S_n [h]}{a_n\sqrt{n}} = 0 \text{ a.s.}
\end{align}
Using \cref{thm:FVGSasymptoticRegularity}, we know that the mapping
\begin{align*}
    z \mapsto \overline{\nu}_z
\end{align*}
is continuous, and since the convergence \cref{eq:placeholderSkorohodFVGS2} holds, we have
\begin{align*}
    \lim_{n \to \infty} \left( h, \overline{\nu}_{\frac{S_n [h]}{a_n \sqrt{n}}} \right) = (h',\overline{\nu}_0) \text{ a.s.}
\end{align*}
Almost sure convergence implies convergence in law, so the result follows.
\end{proof}
\subsection{Overlap distributions}
\begin{theorem} \label{thm:overlapClusterPoints}
If
\begin{align*}
\lim_{n \to \infty} \frac{a_n}{\sqrt{2 \log \log n}} =\infty ,
\end{align*}
then it follows that
\begin{align*}
\mathcal{C} \mathcal{P}\left(  {R_n^{a,b}} \left( \mu_n [h] \otimes \mu_n [h] \right) \right)  = \left\{ \rho_0   \right\} \text{ a.s.}    
\end{align*}
If 
\begin{align*}
\lim_{n \to \infty} \frac{a_n}{\sqrt{2 \log \log n}} = 1 ,   
\end{align*}
then it follows that
\begin{align*}
\mathcal{C} \mathcal{P}\left(  {R_n^{a,b}} \left( \mu_n [h] \otimes \mu_n [h] \right)  \right) = \left\{ \rho_{||z||} : z \in \mathbb{R}^d, \ \left< z, \Sigma^{-1} z \right> \leq 1 \right\} \text{ a.s.}     
\end{align*}  
If $\mathbb{E} || h (i)||^2 (\log_+ || h(i)||)^2 < \infty$ and
\begin{align*}
\lim_{n \to \infty} \frac{a_n}{\sqrt{2 \log \log n}} = 0 , 
\end{align*}
then it follows that
\begin{align*}
\mathcal{C} \mathcal{P}\left(  {R_n^{a,b}} \left( \mu_n [h] \otimes \mu_n [h] \right)  \right) = \left\{ \rho_{||z||} : z \in \mathbb{R}^d \right\} \cup \left\{ \delta_{1 - \frac{d}{\beta}} \right\} \text{ a.s.}     
\end{align*}      
\end{theorem}
\begin{proof}
    By \cref{thm:overlapAsymptotics}, it follows that
    \begin{align*}
        \mathcal{CP} \left(R_n^{a,b} (\mu_n[h] \otimes \mu_n [h]) \right) = \mathcal{CP} \left(\rho^{ \left|\left|\frac{S_n [h]}{a_n \sqrt{n}} \right| \right|} \right) \text{ a.s.}
    \end{align*}
    By \cref{thm:overlapRegularity}, the mapping $R \mapsto \rho^R$ is continuous, and by combining \cref{thm:standardLimits} with \cref{thm:continuityLimitPoints}, it follows that
    \begin{align*}
        \mathcal{CP} \left(\rho^{ \left|\left|\frac{S_n [h]}{a_n \sqrt{n}} \right| \right|} \right) = \overline{\rho^{(\cdot)} \left( \mathcal{CP} \left( \frac{S_n [h]}{a_n \sqrt{n}}\right) \right)} ,
    \end{align*}
    where we understand $\rho^{(\cdot)}$ as the image of the set is acting on. One can now match each scaling with the corresponding scaling and assumptions in \cref{thm:standardLimits}, and the result follows.
\end{proof}
\noindent
Similarly, we have the analogous result to \cref{thm:FVGSconvergenceInLaw}.
\begin{theorem} \label{thm:overlapConvegenceInLaw}
We have
\begin{align*}
\lim_{n \to \infty} {R_n^{a,b}} \left( \mu_n[h]  \otimes \mu_n[h] \right) =  \rho_0 
\end{align*}
in law. 
\end{theorem}
\begin{proof}
    Using \cref{thm:overlapAsymptotics}, it is enough to prove convergence in law of the following object
\begin{align} \label{eq:placeholderSkorohodOverlap1}
    \rho^{\left|\left| \frac{S_n [h]}{a_n \sqrt{n}}\right| \right|}
\end{align}
as $n \to \infty$. By an abuse of notation, using the central limit theorem along with the Skorohod coupling presented in \cref{thm:skorohodCoupling}, it is enough to prove convergence in law of \cref{eq:placeholderSkorohodOverlap1} in the case where
\begin{align*}
    \lim_{n \to \infty} \frac{S_n [h]}{\sqrt{n}} = G \text{ a.s.,}
\end{align*}
where $G$ is a centered Gaussian random variable with covariance $\Sigma$. However, since
\begin{align*}
    \lim_{n \to \infty} a_n = \infty,
\end{align*}
it follows that
\begin{align} \label{eq:placeholderSkorohodOverlap2}
    \lim_{n \to \infty} \frac{S_n [h]}{a_n\sqrt{n}} = 0 \text{ a.s.}
\end{align}
Using \cref{thm:overlapRegularity}, we know that the mapping
\begin{align*}
    R \mapsto \rho^R
\end{align*}
is continuous, and since the convergence \cref{eq:placeholderSkorohodOverlap2} holds, we have
\begin{align*}
    \lim_{n \to \infty} \rho^{\left|\left| \frac{S_n [h]}{a_n \sqrt{n}}\right| \right|} =\rho^0 \text{ a.s.}
\end{align*}
Almost sure convergence implies convergence in law, so the result follows.
\end{proof}
\subsection{Empirical metastates} 
\begin{theorem} \label{thm:empiricalClusterPoints}
If
\begin{align*}
\lim_{N \to \infty}  \frac{a_N}{\sqrt{2 \log \log N}} =\infty ,
\end{align*}
then it follows that
\begin{align*}
\mathcal{C} \mathcal{P}\left(  \overline{\kappa}_N [h] \right)  = \left\{ \delta_{\overline{\nu}_0}   \right\} \text{ a.s.}    
\end{align*}
If 
\begin{align*}
\lim_{N \to \infty} \frac{a_{N}}{\sqrt{2 \log \log N}}  = 1 ,   
\end{align*}
then it follows that
\begin{align*}
\mathcal{C} \mathcal{P}\left(  \overline{\kappa}_N [h] \right)  = \left\{ \int_0^1 dt \ \delta_{\overline{\nu}_{\frac{f(t)}{\sqrt{t}}}} : f \in C_0 ([0,1]), \  \text{f is absolutely continuous}, \ \int_0^1 dt \ \left<f' (t), \Sigma^{-1} f' (t) \right> \leq 1\right\} \text{ a.s.}     
\end{align*}
If
\begin{align*}
\lim_{N \to \infty} \frac{a_N}{\sqrt{2 \log \log N}} = 0 , 
\end{align*}
 $\mathbb{E} || h (i)||^{2} (\ln_+ || h(i)||)^2 < \infty$, and 
\begin{align*}
\lim_{N \to \infty} \frac{\sqrt{2 \ln \ln N}}{a_N} \sup_{t \in [\varepsilon,1]}\left| \frac{a_N}{a_{\lfloor  N t \rfloor}} - 1 \right| = 0 
\end{align*}
for any $\varepsilon > 0$, then it follows that
\begin{align*}
\mathcal{C} \mathcal{P}\left(  \overline{\kappa}_N [h] \right)  = \left\{ \int_0^1 dt \ \delta_{\overline{\nu}_{\frac{f(t)}{\sqrt{t}}}} : f \in C_0 ([0,1])\right\} \text{ a.s.}    
\end{align*}
\end{theorem}
\begin{proof}
    By \cref{thm:empiricalAsymptotic}, it follows that
    \begin{align*}
        \mathcal{CP} (\overline{\kappa}_n[h]) = \mathcal{CP} \left(\int_0^1 dt \ \delta_{\overline{\nu}_{\frac{S_N[h] (t)}{\sqrt{t} a_N \sqrt{N}}}}\right) \text{ a.s.}
    \end{align*}
    By \cref{thm:empiricalRegularity}, the mapping $\phi \mapsto \int_0^1 dt \ \delta_{\overline{\nu}_{\frac{\phi(t)}{\sqrt{t}}}}$ is continuous, and by combining \cref{thm:functionalLimits} with \cref{thm:continuityLimitPoints}, it follows that
    \begin{align*}
        \mathcal{CP} \left(\int_0^1 dt \ \delta_{\overline{\nu}_{\frac{S_N[h] (t)}{\sqrt{t} a_N \sqrt{N}}}}\right) = \overline{\int_0^1 dt \ \delta_{\overline{\nu}_{\frac{\cdot}{\sqrt{t}}}} \left( \mathcal{CP} \left( \frac{S_N [h] (\cdot)}{a_N \sqrt{N}}\right) \right)} ,
    \end{align*}
    where we understand $\int_0^1 dt \ \delta_{\overline{\nu}_{\frac{\cdot}{\sqrt{t}}}}$ as the image of the set is acting on. One can now match each scaling with the corresponding scaling and assumptions in \cref{thm:functionalLimits}, and the result follows.
\end{proof}
\noindent
Finally, we have the analog to \cref{thm:FVGSconvergenceInLaw} for the empirical metastates.
\begin{theorem} \label{thm:empiricalConvergenceInLaw} If 
\begin{align*}
\lim_{N \to \infty} \frac{\sqrt{2 \ln \ln N}}{a_N} \sup_{t \in [\varepsilon,1]}\left| \frac{a_N}{a_{\lfloor  N t \rfloor}} - 1 \right| = 0 
\end{align*}
for any $\varepsilon > 0$, then we have
\begin{align*}
\lim_{N \to \infty} \overline{\kappa}_N [h] = \delta_{\overline{\nu}_0}    
\end{align*}
in law.
\end{theorem}
\begin{proof} Using \cref{thm:empiricalAsymptotic}, it is enough to prove convergence in law of the following object
\begin{align} \label{eq:placeholderSkorohod1}
    \int_0^1 dt \ \delta_{\overline{\nu}_{\frac{S_N [h](t)}{\sqrt{t} a_N \sqrt{N}}}}
\end{align}
as $N \to \infty$. By an abuse of notation, using the functional central limit theorem along with the Skorohod coupling presented in \cref{thm:skorohodCoupling}, it is enough to prove convergence in law of \cref{eq:placeholderSkorohod1} in the case where
\begin{align*}
    \lim_{N \to \infty} \frac{S_N [h] (\cdot)}{\sqrt{N}} = B(\cdot) \text{ a.s.,}
\end{align*}
where $B$ is a Brownian motion on $[0,1]$ with covariance $\Sigma$. However, since
\begin{align*}
    \lim_{N \to \infty} a_N = \infty,
\end{align*}
it follows that
\begin{align} \label{eq:placeholderSkorohod2}
    \lim_{N \to \infty} \frac{S_N [h] (\cdot)}{a_N\sqrt{N}} = 0 \text{ a.s.}
\end{align}
Using \cref{thm:empiricalRegularity}, we know that the functional
\begin{align*}
    \phi \mapsto \int_0^1 dt \ \delta_{\overline{\nu}_{\frac{\phi(t)}{\sqrt{t}}}}
\end{align*}
is continuous, and since the convergence \cref{eq:placeholderSkorohod2} holds, we have
\begin{align*}
    \lim_{N \to \infty} \int_0^1 dt \ \delta_{\overline{\nu}_{\frac{S_N [h](t)}{\sqrt{t} a_N \sqrt{N}}}} = \delta_{\overline{\nu}_0} \text{ a.s.}
\end{align*}
Almost sure convergence implies convergence in law, so the result follows.
\end{proof}
\noindent
We complete the main results by now supplying a result concerning the characterization of the limit points of the Newman-Stein metastates in the case where $a_n = 1$ for all $n$. Note that this regime was considered in \cite{KoKu2025a}, but the results summarized in \cite[Table 2]{KoKu2025a} do not contain the following limit point result.
\begin{theorem} \label{thm:NSLimitPointsConstantDownscaling}
    If
    \begin{align*}
        a_N = 1
    \end{align*}
    for all $N \in \mathbb{N}$, then it follows that
    \begin{align*}
\mathcal{C} \mathcal{P}\left(  \overline{\kappa}_N [h] \right)  = \left\{ \int_0^1 dt \ \delta_{\overline{\nu}_{\frac{f(t)}{\sqrt{t}}}} : f \in C_0 ([0,1])\right\} \text{ a.s.}    
\end{align*}
\end{theorem}
\begin{proof}
First, we observe that both \cref{thm:empiricalAsymptotic} and \cref{thm:empiricalRegularity} are valid for the case where $a_N = 1$ is a constant. By following the proof of the third claim in \cref{thm:empiricalClusterPoints}, we see that the result follows if we are able to prove that
\begin{align*}
    \mathcal{CP} \left( \frac{S_N [h] (\cdot)}{\sqrt{N}}\right) \supset C_0 ([0,1]) \text{ a.s.,}
\end{align*}
and we remark that the opposite inclusion is true automatically. To that end, with no further moment finitness conditions for the random field $h$, the functional central limit theorem holds, and we have
\begin{align*}
    \lim_{N \to \infty} \frac{S_N [h] (\cdot)}{\sqrt{N}} = B(\cdot) ,
\end{align*}
where $B$ is a Brownian motion with covariance $\Sigma$. By Levy's forgery theorem or the Brownian support theorem, it follows that
\begin{align*}
    \mathbb{P}(B \in B_\infty (f, \varepsilon)) > 0
\end{align*}
for any $f \in C_0 ([0,1])$ and any $\varepsilon > 0$, where we recall that $B_\infty (f, \varepsilon)$ is the ball with center $f$ and radius $\varepsilon$ in the space $C_0 ([0,1])$ with the supremum norm as the metric. Observe then that the following limsup inequality holds
\begin{align*}
    \mathbb{P} \left( \frac{S_N [h] (\cdot)}{\sqrt{N}} \in B_\infty (f, \varepsilon) \text{ i.o}\right) &\geq \limsup_{N \to \infty} \mathbb{P} \left( \frac{S_N [h] (\cdot)}{\sqrt{N}} \in B_\infty (f, \varepsilon) \right) \\&\geq  \liminf_{N \to \infty} \mathbb{P} \left( \frac{S_N [h] (\cdot)}{\sqrt{N}} \in B_\infty (f, \varepsilon) \right) \\ &\geq \mathbb{P}(B \in B_\infty (f, \varepsilon)) > 0 ,
\end{align*}
where the final inequality follows by the portmanteau theorem. Note also that
\begin{align*}
    \left\{ \liminf_{N \to \infty} \sup_{t \in [0,1]} \left| \left| \frac{S_N [h] (t)}{\sqrt{N}} - f (t)\right| < 2 \varepsilon \right|\right\} \supset \left\{\frac{S_N [h] (\cdot)}{\sqrt{N}} \in B_\infty (f, \varepsilon) \text{ i.o} \right\} .
\end{align*}
Since the event
\begin{align*}
   \left\{ \liminf_{N \to \infty} \sup_{t \in [0,1]} \left| \left| \frac{S_N [h] (t)}{\sqrt{N}} - f (t)\right| < 2 \varepsilon \right|\right\}
\end{align*}
belongs to the exchangeable sigma algebra, and has positive probability, by the Hewitt-Savage theorem, it follows that 
\begin{align} \label{eq:functionalInfinitelyOften}
    \mathbb{P} \left( \frac{S_N [h] (\cdot)}{\sqrt{N}} \in B_\infty (f, \varepsilon) \text{ i.o}\right) = 1 \ .
\end{align}
Since $C_0 ([0,1])$ is separable, there exists $\{f_n \}_{n \in \mathbb{N}}$ such that $\overline{\{ f_n \}_{n \in \mathbb{N}}} = C_0 ([0,1])$. Now, using \cref{eq:functionalInfinitelyOften}, it follows that
\begin{align*}
    \mathbb{P} \left( \bigcap_{n \in \mathbb{N}, \varepsilon \in \mathbb{Q}_{+}} \left\{ \frac{S_N [h] (\cdot)}{\sqrt{N}} \in B_\infty (f_n, \varepsilon) \text{ i.o} \right\} \right) = 1 .
\end{align*}
Now any $g \in C_0 ([0,1])$ can be approximated by random subsequences contained in this intersection, and the result follows.
\end{proof}
\section*{Acknowledgements}
\noindent
K.K. gratefully acknowledges financial support of the European Research Council through the ERC StG MaTCh, grant agreement n. 101117299. C.K. thanks Herold Dehling for a useful discussion on laws of the iterated logarithm in function spaces.  

\noindent

\section*{Declaration of generative AI and AI-assisted technologies in the \\ manuscript preparation process}

 During the preparation of this work, the authors used 
 OpenAI GPT-6 Astra
  in order to proofread. After using this service, the authors reviewed and edited the content as needed and take full responsibility for the content of the published article.

\end{document}